\pdfoutput=1
\documentclass[
twocolumn,
amsmath,amssymb,
prl,
raggedbottom
]{revtex4}

\usepackage[usenames,dvipsnames]{xcolor}
 
\usepackage{microtype}
\usepackage{amssymb} 
\usepackage{amsmath}
\usepackage{mathtools}
\usepackage{amsfonts}    
\usepackage{dsfont}
\usepackage{pdfpages}
\usepackage{verbatim}

\usepackage{tensor}
\usepackage{mathrsfs}
\usepackage{textgreek} 
\usepackage[mathscr]{euscript}
\usepackage[smalltableaux]{ytableau}
\ytableausetup{centertableaux}
\usepackage{tikz}
\usetikzlibrary{decorations.pathreplacing, decorations.markings,calc,shapes.misc,decorations.pathmorphing,patterns.meta, math, shadings, backgrounds}
\usepackage{slashed}
\usepackage{datetime}
\definecolor{MathematicaBlue}{rgb}{0.368, 0.507, 0.710}
\definecolor{MathematicaYellow}{rgb}{0.881,0.611,0.142}
\definecolor{MathematicaGreen}{rgb}{0.560,0.692,0.195}
\definecolor{MathematicaRed}{rgb}{0.923,0.386,0.209}
\definecolor{MathematicaPurple}{rgb}{0.528,0.471,0.701}
\definecolor{blob}{RGB}{155, 198, 232}
\definecolor{prop}{RGB}{234, 162, 158}
\definecolor{blobdark}{RGB}{80, 135, 190}
\definecolor{propdark}{RGB}{185, 95, 90}
\definecolor{bloblight}{RGB}{210, 230, 248}
\definecolor{proplight}{RGB}{248, 220, 218}

\usepackage{hyperref}
\hypersetup{
    pdfencoding=unicode,
	colorlinks=true,
	urlcolor=Maroon,
	linkcolor=RoyalBlue,
	citecolor=Maroon,
	pdftitle={Summing up superstring scattering},
	pdfauthor={Lorenz Eberhardt and Sebastian Mizera},
	pdfdisplaydoctitle=true,
	pdfstartview=FitH,
	linktocpage=true
}

\usepackage[compatibility=false]{caption}
\usepackage{subcaption}
  \makeatletter
  \AtBeginDocument{%
  \long\def\@makecaption#1#2{%
    \par
    \vskip\abovecaptionskip
    \begingroup
     \small\rmfamily
     \sbox\@tempboxa{%
      \let\\\heading@cr
      \textbf{#1:} #2%
     }%
     \@ifdim{\wd\@tempboxa >\hsize}{%
      \begingroup
       \samepage
       \flushing
       \let\footnote\@footnotemark@gobble
       \textbf{#1:} #2\par
      \endgroup
     }{%
       \global \@minipagefalse
       \hb@xt@\hsize{\hfil\unhbox\@tempboxa\hfil}%
     }%
    \endgroup
    \vskip\belowcaptionskip
  }%
  }
  \makeatother

\usepackage{orcidlink}
\usepackage{bbm}
\usepackage{enumitem}
\usepackage[normalem]{ulem}

\makeatletter
  \renewcommand\paragraph{\@startsection{paragraph}{4}{\z@}{1ex \@plus.5ex \@minus.2ex}{-1em}{\normalfont\normalsize\bfseries}}
\makeatother

\newcommand{\ba}{\begin{align}}

\newcommand{\be}{\begin{equation}}
\newcommand{\ee}{\end{equation}}
\def\bd{\begin{tikzpicture}}
\def\ed{\end{tikzpicture}}

\DeclareMathOperator\tr{tr}

\renewcommand\Im{\mathop{\text{Im}}}

\renewcommand\Re{\mathop{\text{Re}}}
\newcommand\Res{\mathop{\text{Res}}}
\allowdisplaybreaks[1]
\DeclareMathAlphabet{\mathbbold}{U}{bbold}{m}{n}

\newcommand\CC{\mathbb{C}}
\newcommand\ZZ{\mathbb{Z}}
\newcommand\RR{\mathbb{R}}
\newcommand\HH{\mathbb{H}}

\newcommand\NN{\mathbb{N}}

\newcommand\PP{\mathbb{P}}

\renewcommand\d{\text{d}}

\newcommand{\nn}{\nonumber}

\newcommand{\e}{\mathrm{e}}

\renewcommand{\le}{\leqslant}
\renewcommand{\ge}{\geqslant}
\renewcommand{\leq}{\leqslant}
\renewcommand{\geq}{\geqslant}

\begin{document}

\title{Summing up superstring scattering}

\author{Lorenz Eberhardt \orcidlink{0000-0003-1912-2211}}%
\affiliation{%
Institute for Theoretical Physics,
University of Amsterdam, Amsterdam, 1098XH, NL
}

\author{Sebastian Mizera \orcidlink{0000-0002-8066-5891}}%
\affiliation{%
Center for Theoretical Physics, Department of Physics,\\
Columbia University, Pupin Hall,
538 West 120th Street, New York, NY 10027, USA
}

\begin{abstract}\noindent
String theory's perturbative S-matrix is defined as a sum over worldsheet geometries, yet explicit scattering amplitudes beyond tree level at finite energies had remained out of reach until recently. We build on recent methods that convert moduli-space integrals into convergent sums, making the resonance structure of string amplitudes manifest and avoiding the exponential cancellations that plague direct numerical evaluation. This allows us to compute resummed partial waves and quantify inelasticity of the resonances. As a benchmark of our understanding of string perturbation theory, we present the four-graviton amplitude in type II superstring theory with its resonance poles resummed, connecting the low-energy effective field theory regime to high energies. In the high-energy fixed-angle regime, we classify all the dominant complex saddle points which produce increasingly erratic oscillations.
\end{abstract}

\maketitle

\makeatletter
\g@addto@macro\bfseries{\boldmath}
\makeatother

\section{Introduction}

For nearly half a century, superstring theory has stood as a leading candidate for a unified theory of quantum gravity. Its perturbative S-matrix is elegantly defined as a sum over all geometries and topologies of the worldsheet---the surface laid out by strings traversing space-time---weighted by the action measuring its area. In principle, this prescription contains all the information about the spectrum and interactions of the theory. In practice, however, extracting concrete numbers from this formalism has proven notoriously difficult beyond the tree-level approximation. This state of affairs stands in stark contrast to the ethos of physics as a precision science: can we truly claim to understand string theory if we cannot reliably compute its theoretical predictions to high accuracy?

\paragraph{\textbf{Lorentzian worldsheets.}}
One of the troubles with string perturbation theory is that it is conventionally formulated using \emph{Euclidean} surfaces, even though space-time is intrinsically \emph{Lorentzian}. One can draw an analogy with field-theoretic Feynman diagrams, whose evaluation involves integrals of the form
\be
\int \frac{\d^4 \ell}{\ell^2 + m^2}\, \mathcal{I}(\ell)\, ,
\ee
where $\mathcal{I}$ is the remaining part of the integrand.
In the Euclidean signature $\ell^2 > 0$ and the integral is well-defined, modulo possible ultraviolet and infrared divergences which do not concern us. In Lorentzian signature $\ell^2 < 0$ and there is a singularity at $-\ell^2 = m^2$. The conventional way of resolving this issue is including the Feynman $i\varepsilon$ prescription, or equivalently, engineering a new integration contour that avoids the pole. The way such a choice is made is dictated by causality of mode propagation.

String theory has an entirely analogous problem. In 2013, Witten outlined how to think about the $i\varepsilon$ prescription in string theory \cite{Witten:2013pra}: it is only needed when the string worldsheet becomes so thin that it effectively behaves as a particle worldline. In those cases, we simply apply the traditional field-theoretic Feynman $i\varepsilon$ prescription.
Despite the simplicity of the prescription, implementing it in practice meets a number of technical challenges that were resolved only recently through one-loop level \cite{Eberhardt:2022zay,Eberhardt:2023xck,Baccianti:2025whd} (see \cite{DHoker:1993hvl,DHoker:1993vpp,DHoker:1994gnm,Berera:1992tm} for earlier work).

\begin{figure}
\centering
\includegraphics[width=\columnwidth]{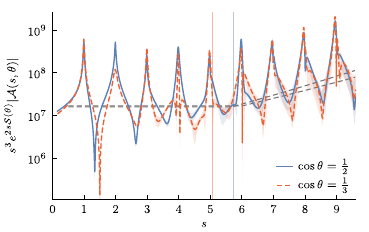}
\caption{\label{fig:plot}Absolute value of the four-graviton amplitude $\mathcal{A}(s,\theta)$ divided by the tree-level asymptotics $s^{-3} \e^{-2s \mathcal{S}(\theta)}$ (see \eqref{eq:on-shell-action}), plotted for string coupling $g_\text{s} = 0.2$ at two different scattering angles $\theta$, as a function of $s$. The vertical lines indicate the estimate $2 \log(1/g_\text{s})/\mathcal{S}(\theta)$ of where the tree-level approximation is surpassed by one-loop contributions, while the dashed lines show the Gross--Mende scaling. The bands show the range over resummations that agree through $\mathcal{O}(g_\text{s}^4)$, and the numerical errors are mostly thinner than the lines (App.~\ref{app:amplitude}).}
\end{figure}

\paragraph{\textbf{Strings at finite energies.}}
Historically, most of the computations in string perturbation theory have been performed at two frontiers: the very low and the very high energy, see \cite{Mafra:2022wml,DiVecchia:2023frv} for reviews. In the low energy, string theory can be understood in the framework of effective field theory with specific values of couplings, and therefore does not see what makes string theory string theory: the infinite tower of resonances. On the other hand, the high energy can be studied from two perspectives, at fixed angle or at fixed momentum transfer. In the former, strings are thought to exhibit exponential softness \cite{Veneziano:1968yb,Gross:1987ar,Gross:1987kza,Gross:1989ge}, while in the latter they exhibit universal growth tied to the exchange of graviton modes \cite{Amati:1987wq}.

Our understanding of string theory would not be complete unless we can make reliable predictions at finite energies, connecting the regimes discussed above. \emph{We propose a benchmark to test this understanding}: being able to produce a plot of S-matrix elements that, on the one hand, connects to the low-energy regime, and on the other, would allow us to verify old conjectures about the high-energy behavior. Since obtaining analytic expressions for string scattering at intermediate energies seems hopeless, we resort to numerics.

\begin{figure}
\centering
\includegraphics[width=\columnwidth]{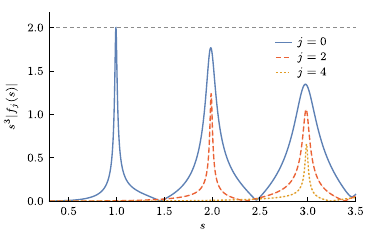}
\caption{\label{fig:fj}Absolute value of the partial-wave amplitude $f_j(s)$ multiplied by $s^3$ for $j=0,2,4$, as a function of $s$ at $g_\text{s} = 0.2$. The numerical errors are no thicker than the width of the lines. Unitarity imposes $s^3 |f_j(s)| \leq 2$ which is saturated at $s=1$, $j=0$.}
\end{figure}

Fig.~\ref{fig:plot} shows the first computation of a closed-string amplitude with one-loop mass shifts and widths resummed into its poles. The absolute value of the four-graviton amplitude $\mathcal{A}(s,\theta)$, stripped of its polarization-dependent factor (see App.~\ref{app:amplitude}), is shown as a function of the energy squared $s$ (in the units in which $\alpha' = 4$) at string coupling $g_\text{s}=0.2$ for the two scattering angles $\cos \theta=\frac{1}{2}$ and $\cos \theta=\frac{1}{3}$.
The tree-level approximation dominates for $s \lesssim 2 \log(1/g_\text{s}) / \mathcal{S}(\theta)$, at which point one-loop takes over and is dominant until $s \lesssim 6 \log(1/g_\text{s}) / \mathcal{S}(\theta)$ with
\be\label{eq:on-shell-action}
\mathcal{S}(\theta) = - \sin^2(\tfrac{\theta}{2}) \log \!\left( \sin^2\!(\tfrac{\theta}{2}) \right) - \cos^2(\tfrac{\theta}{2}) \log \!\left( \cos^2\! (\tfrac{\theta}{2}) \right)  \!.
\ee
The division between tree- and one-loop dominance is indicated with vertical lines (even higher energies are dominated by higher-loop orders).

Fig.~\ref{fig:fj} plots the absolute values of the partial-wave coefficients $f_j(s)$, which allows us to probe inelasticity of string scattering in different channels. Due to Bose symmetry, only even-$j$ partial waves are non-zero. The unitarity bound $s^3 |f_j| \leq 2$ is  saturated for scalars at $s=1$, as required by elastic unitarity at this order. This pattern continues at higher integer values of $s$ though the amplitude is less and less elastic due to the proliferation of two-particle channels. We observe \emph{low-spin dominance} \cite{Bern:2021ppb}: at each plotted level, the resonance peaks decrease with spin.

Both plots were produced using publicly available data \cite{baccianti_2026_18242394} and new computations performed with the package \texttt{StringQMC} \cite{Baccianti:2025whd}.
Details are given in App.~\ref{app:amplitude}.

\section{Space-time signature}

Numerical evaluation of Feynman integrals in Lorentzian kinematics has a familiar nemesis: the $i\varepsilon$ prescription. Including it ``by hand'' or via an infinitesimal contour deformation produces numerical instabilities, prompting development of alternative methods \cite{Soper:1999xk,Binoth:2005ff,Mizera:2021fap,Borinsky:2023jdv,Calisto:2023vmm,Jones:2026tkf}. The case of string theory is no different, and in fact, more complicated since there is an infinite number of modes propagating through the worldsheet and each of them needs a prescription. 

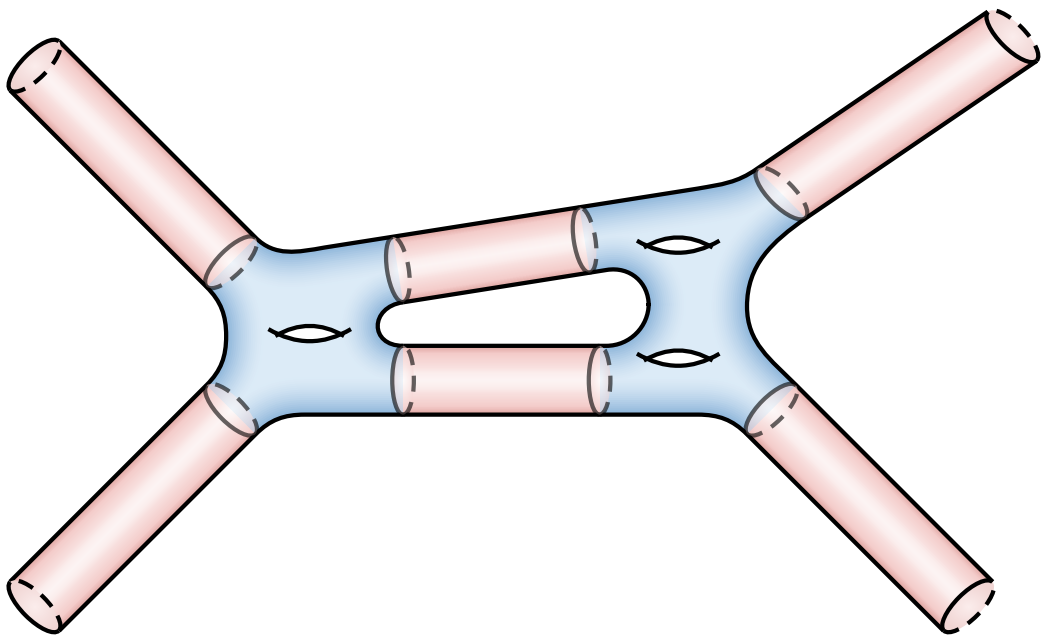
\begin{figure}
    \centering
    \colorlet{tubeEdge}{propdark!50!prop!75!white}
    \colorlet{tubeShade}{prop!55!white}
    \colorlet{tubeMid}{prop!35!white}
    \colorlet{tubeLight}{prop!12!white}
    \pgfdeclareverticalshading{tube}{100bp}{color(0bp)=(tubeEdge); color(25bp)=(tubeEdge);
      color(31bp)=(tubeShade); color(40bp)=(tubeMid); color(45bp)=(tubeLight!70!tubeMid); color(50bp)=(tubeLight);
      color(55bp)=(tubeLight!70!tubeMid); color(60bp)=(tubeMid); color(69bp)=(tubeShade); color(75bp)=(tubeEdge); color(100bp)=(tubeEdge)}
    \colorlet{blobBase}{blob!35!white}
    \colorlet{blobEdge}{blobdark!55!blob!80!white}
    \newcommand{\tubeshade}[6]{%
      \begin{scope}
        \clip #1;
        \begin{scope}[shift={(#2,#3)}, rotate=#4]
          \pgflowlevelsynccm
          \shade[shading=tube] (-#5-.2,-#6) rectangle (#5+.2,#6);
        \end{scope}
      \end{scope}}
    \begin{tikzpicture}[scale=.65]

    \def\blobpath{(-.5,0) to (-1,.5)
      to[out=45, in=-90] (-.8,1)
      to[out=90, in=-45] (-1,1.5)
      to (-.5,2)
      to[out=-45, in=-170] (.2,1.9)
      to (4,2.5)
      to[out=10, in=-145] (4.6,2.7)
      to (5.1,2.2)
      to[out=-145, in=90] (4.5,1.3)
      to[out=-90, in=135] (5,.5)
      to (4.5,0)
      to[out=135, in=0] (4,0.2)
      to (0,0.2)
      to[out=180, in=45] (-.5,0)}
    \def\blobrim{(-.5,2) to[out=-45, in=-170] (.2,1.9) to (4,2.5) to[out=10, in=-145] (4.6,2.7)
      (-.5,0) to[out=45, in=180] (0,0.2) to (4,0.2) to[out=0, in=135] (4.5,0)
      (-1,.5) to[out=45, in=-90] (-.8,1) to[out=90, in=-45] (-1,1.5)
      (5.1,2.2) to[out=-145, in=90] (4.5,1.3) to[out=-90, in=135] (5,.5)}
    \def\looprim{[rounded corners=8pt] (1,.9) -- (3.5,.9) -- (3.5,1.74) -- (1,1.3429)
      [sharp corners] (1,1.3429) to[looseness=2, out=188.13, in=180] (1,.9)}

    \fill[blobBase] \blobpath;
    \begin{scope}
      \clip \blobpath;
      \foreach \k in {0,...,17} {
        \pgfmathsetmacro{\w}{14*(1-\k/18)}
        \pgfmathsetmacro{\p}{100*((\k+1)/18)^1.6}
        \draw[line width=\w pt, line cap=round, blobEdge!\p!blobBase] \blobrim;
        \draw[line width=\w pt, line cap=round, blobEdge!\p!blobBase] \looprim;
      }
    \end{scope}

    \tubeshade{(-2.5,-2) -- (-3,-1.5) -- (-1,.5) -- (-.5,0) -- cycle}{-1.75}{-.75}{45}{1.4142}{.35355}
    \tubeshade{(-3,3.5) -- (-2.5,4) -- (-.5,2) -- (-1,1.5) -- cycle}{-1.75}{2.75}{-45}{1.4142}{.35355}
    \tubeshade{(6.95,4.3) -- (7.45,3.8) -- (5.1,2.2) -- (4.6,2.7) -- cycle}{6.025}{3.25}{34.25}{1.4215}{.3475}
    \tubeshade{(7,-1.5) -- (6.5,-2) -- (4.5,0) -- (5,.5) -- cycle}{5.75}{-.75}{-45}{1.4142}{.35355}
    \tubeshade{(1,.2) rectangle (3,.9)}{2}{.55}{0}{1}{.35}
    \tubeshade{(1,1.3429) -- (2.9,1.6429) -- (2.7947,2.3097) -- (.8947,2.0097) -- cycle}{1.8974}{1.8263}{8.973}{.96175}{.33750}

    \foreach \sx/\sy in {0.05/1, 3.8/1.9, 3.8/0.75} {
      \begin{scope}[shift={(\sx,\sy)}]
        \fill[black!40, opacity=0.2, yshift=-0.7pt]
          (-.31,.02) to[bend right=22] (.31,.02)
          -- (.25,-.007) to[bend right=22] (-.25,-.007) -- cycle;
        \fill[white] (-.42,.07) to[bend right=30] (.42,.07)
          -- (.35,0) to[bend right=30] (-.35,0) -- cycle;
      \end{scope}
    }

    \draw[thick] (-2.5,-2) to (-.5,0) to[out=45, in=180] (0,0.2) to (4,0.2) to[out=0, in=135] (4.5,0) to (6.5,-2);
    \draw[thick] (-3,-1.5) to (-1,.5) to[out=45, in=-90] (-.8,1) to[out=90, in=-45] (-1,1.5) to (-3,3.5);
    \draw[thick] (-2.5,4) to (-.5,2) to[out=-45, in=-170] (.2,1.9) to (4,2.5) to[out=10, in=-145] (4.6,2.7) to (6.95,4.3);
    \draw[thick] (7.45,3.8) to (5.1,2.2) to[out=-145, in=90] (4.5,1.3) to[out=-90, in=135] (5,.5) to (7,-1.5);

    \foreach \sx/\sy in {0.05/1, 3.8/1.9, 3.8/0.75} {
      \begin{scope}[shift={(\sx,\sy)}]
        \draw[thick, bend right=30] (-.42,.07) to (.42,.07);
        \draw[thick, bend left=30] (-.35,0) to (.35,0);
      \end{scope}
    }

    \fill[white] (.95,.9) -- (1.05,.9) -- (1.05,1.35) -- (.95,1.33);
    \draw[thick, rounded corners=8pt, fill=white]
      (1,.9) -- (3.5,.9) -- (3.5,1.74) -- (1,1.3429);
    \draw[thick, looseness=2, fill=white] (1,1.3429) to[out=188.13, in=180] (1,.9);

    \begin{scope}[shift={(-2.75,-1.75)}, rotate=135]
      \shade[inner color=prop!20!white, outer color=propdark!45!prop!35!white]
        (0,0) ellipse (0.35 and 0.13);
      \draw[thick] (0.35,0) arc (0:180:0.35 and 0.13);
      \draw[thick, densely dashed] (-0.35,0) arc (180:360:0.35 and 0.13);
    \end{scope}
    \begin{scope}[shift={(-2.75,3.75)}, rotate=45]
      \shade[inner color=prop!20!white, outer color=propdark!45!prop!35!white]
        (0,0) ellipse (0.35 and 0.13);
      \draw[thick] (0.35,0) arc (0:180:0.35 and 0.13);
      \draw[thick, densely dashed] (-0.35,0) arc (180:360:0.35 and 0.13);
    \end{scope}
    \begin{scope}[shift={(7.2,4.05)}, rotate=-45]
      \shade[inner color=prop!20!white, outer color=propdark!45!prop!35!white]
        (0,0) ellipse (0.35 and 0.13);
      \draw[thick, densely dashed] (0.35,0) arc (0:180:0.35 and 0.13);
      \draw[thick] (-0.35,0) arc (180:360:0.35 and 0.13);
    \end{scope}
    \begin{scope}[shift={(6.75,-1.75)}, rotate=45]
      \shade[inner color=prop!20!white, outer color=propdark!45!prop!35!white]
        (0,0) ellipse (0.35 and 0.13);
      \draw[thick] (0.35,0) arc (0:180:0.35 and 0.13);
      \draw[thick, densely dashed] (-0.35,0) arc (180:360:0.35 and 0.13);
    \end{scope}

    \begin{scope}[shift={(-.75,.25)}, rotate=135]
      \shade[inner color=white, outer color=prop!45!white, opacity=0.55]
        (0,0) ellipse (0.35 and 0.13);
      \draw[thick, opacity=0.6] (0.35,0) arc (0:180:0.35 and 0.13);
      \draw[thick, densely dashed, opacity=0.6] (-0.35,0) arc (180:360:0.35 and 0.13);
    \end{scope}
    \begin{scope}[shift={(-.75,1.75)}, rotate=45]
      \shade[inner color=white, outer color=prop!45!white, opacity=0.55]
        (0,0) ellipse (0.35 and 0.13);
      \draw[thick, opacity=0.6] (0.35,0) arc (0:180:0.35 and 0.13);
      \draw[thick, densely dashed, opacity=0.6] (-0.35,0) arc (180:360:0.35 and 0.13);
    \end{scope}
    \begin{scope}[shift={(4.85,2.45)}, rotate=-45]
      \shade[inner color=white, outer color=prop!45!white, opacity=0.55]
        (0,0) ellipse (0.35 and 0.13);
      \draw[thick, densely dashed, opacity=0.6] (0.35,0) arc (0:180:0.35 and 0.13);
      \draw[thick, opacity=0.6] (-0.35,0) arc (180:360:0.35 and 0.13);
    \end{scope}
    \begin{scope}[shift={(4.75,.25)}, rotate=45]
      \shade[inner color=white, outer color=prop!45!white, opacity=0.55]
        (0,0) ellipse (0.35 and 0.13);
      \draw[thick, opacity=0.6] (0.35,0) arc (0:180:0.35 and 0.13);
      \draw[thick, densely dashed, opacity=0.6] (-0.35,0) arc (180:360:0.35 and 0.13);
    \end{scope}

    \begin{scope}[shift={(1,0.55)}, rotate=90]
      \shade[inner color=white, outer color=prop!45!white, opacity=0.55]
        (0,0) ellipse (0.35 and 0.11);
      \draw[thick, opacity=0.6] (0.35,0) arc (0:180:0.35 and 0.11);
      \draw[thick, densely dashed, opacity=0.6] (-0.35,0) arc (180:360:0.35 and 0.11);
    \end{scope}
    \begin{scope}[shift={(3,0.55)}, rotate=90]
      \shade[inner color=white, outer color=prop!45!white, opacity=0.55]
        (0,0) ellipse (0.35 and 0.11);
      \draw[thick, opacity=0.6] (0.35,0) arc (0:180:0.35 and 0.11);
      \draw[thick, densely dashed, opacity=0.6] (-0.35,0) arc (180:360:0.35 and 0.11);
    \end{scope}

    \begin{scope}[shift={(0.9474,1.6763)}, rotate=99]
      \shade[inner color=white, outer color=prop!45!white, opacity=0.55]
        (0,0) ellipse (0.335 and 0.11);
      \draw[thick, opacity=0.6] (0.335,0) arc (0:180:0.335 and 0.11);
      \draw[thick, densely dashed, opacity=0.6] (-0.335,0) arc (180:360:0.335 and 0.11);
    \end{scope}
    \begin{scope}[shift={(2.8474,1.9763)}, rotate=99]
      \shade[inner color=white, outer color=prop!45!white, opacity=0.55]
        (0,0) ellipse (0.335 and 0.11);
      \draw[thick, opacity=0.6] (0.335,0) arc (0:180:0.335 and 0.11);
      \draw[thick, densely dashed, opacity=0.6] (-0.335,0) arc (180:360:0.335 and 0.11);
    \end{scope}

\end{tikzpicture}
    \caption{Witten's $i\varepsilon$ prescription on a higher-genus worldsheet. Long internal and external tubes (red) carry a Lorentzian metric, while the remaining compact patches (blue) carry a Euclidean metric.}
    \label{fig:Euclidean-Lorentzian-worldsheet}
\end{figure}

\paragraph{\textbf{Contours.}}
Following the suggestion of Witten \cite{Witten:2013pra}, the $i \varepsilon$ prescription can be correctly accounted for in string theory integrals as follows. One first analytically continues the integrand from $\mathcal{M}_{g,n}$ to the complexification $\mathcal{M}_{g,n}^\CC$, corresponding roughly to the moduli space of conformal structures of complex metrics on the worldsheet. While most introductory texts work with Euclidean worldsheets for convenience, space-time is Lorentzian, and so should be the worldsheet. Topology prevents one from imposing a globally Lorentzian metric on the worldsheet. Witten proposed the next best option: a worldsheet that is Lorentzian where it has to be, and Euclidean where it can get away with it. Concretely, whenever an internal tube of the worldsheet becomes long compared to its circumference, the direction along the tube is taken to be Lorentzian, while the rest of the surface supports a Euclidean metric, see Fig.~\ref{fig:Euclidean-Lorentzian-worldsheet}.

The length of the tube is identified with a Schwinger proper time $t$, and analytic continuation to Lorentzian signature corresponds to the Wick rotation $t \to i t$. On the moduli space side, one typically introduces charts in which degenerations are described in terms of plumbing parameters $q$, related to the Schwinger parameter as $q=\mathrm{e}^{-t}$, so that the resulting contour looks like a winding contour around $q=0$. There are several choices involved in the definition of the contour, such as the threshold at which a tube counts as long, but these are all related by contour deformations that have no bearing on the actual amplitude.
The resulting contour integral is convergent and makes the analytic features of the amplitude, such as poles and thresholds, manifest \cite{Eberhardt:2023xck,Baccianti:2025whd}.

An equivalent prescription is also produced by (closed) string field theory (SFT), where regions of the moduli space near degenerations are replaced by explicit propagators that implement the $i\varepsilon$ as in field theory \cite{Sen:2024nfd}.

\paragraph{\textbf{UV softness: saddle points.}} The representation of the amplitude as a contour integral over the resulting contour $\Gamma$ is useful for analytic explorations of string amplitudes. It is less useful for numerical explorations. The problem can already be seen in the tree-level (Virasoro--Shapiro) amplitude of the bosonic string, which has the integral representation
\be 
\mathcal{A}_{\text{VS}}=\int_\Gamma \frac{\d z \,\d \tilde{z}}{2i}\, (z\tilde{z})^{-2-s} \left[(1-z)(1-\tilde{z})\right]^{-2-t}\ . \label{eq:Virasoro-Shapiro-integral}
\ee
Analytic continuation to $\mathcal{M}_{0,4}^\CC$ amounts to promoting $z$ and $\tilde{z}$ to independent complex variables. The contour $\Gamma$ is modified near $z,\tilde{z}=0,\,1,\,\infty$ corresponding to the $s$-, $t$- and $u$-channel exchange diagrams, and is a version of the famous Pochhammer contour, see \cite{Eberhardt:2024twy} for details.

At high energies, the amplitude is exponentially soft with the leading behavior $\mathcal{A}_{\text{VS}} \sim \mathrm{e}^{-2 s \mathcal{S}(\theta)}$ where $\mathcal{S}(\theta)$ is given in \eqref{eq:on-shell-action} and the scattering angle $\theta$ is given by $\cos \theta = 1 + 2t/s$. However, the integrand at a typical point on the contour $\Gamma$, say $z=\tilde{z}=\frac{1}{2}$, behaves like $4^{s \cos^2(\theta/2)}$, which \emph{grows} exponentially in $s$. Thus there is an exponential cancellation in the integral \eqref{eq:Virasoro-Shapiro-integral} which makes it infeasible to access intermediate or high energies by direct numerical integration.

The exponential suppression of \eqref{eq:Virasoro-Shapiro-integral} can be deduced from the integral representation by noticing that it exhibits a saddle point at $z=\tilde{z}= \frac{s}{s+t}$. The saddle-point approximation becomes applicable for large $s$. The integrand behaves like $\mathrm{e}^{-2 s \mathcal{S}(\theta)}$ at this location, which leads to exponential suppression. In practice, it is however very hard to construct the steepest descent contour explicitly and use it for numerical integration; see \cite{Eberhardt:2024twy, Figueiredo:2025fnr} for recent progress. Therefore, we now turn to an alternative.

\section{Trading integrals for sums} \label{sec:trading-integrals-for-sums}
We will now describe recent progress in leveraging contour deformation methods.

\paragraph{\textbf{Residue theorem.}} String amplitudes are expressed as higher-dimensional contour integrals over $\Gamma \subset\mathcal{M}_{g,n}^\CC$. The integrand extends holomorphically to $\mathcal{M}_{g,n}^\CC$, so the full machinery of complex analysis applies and $\Gamma$ can be freely deformed. In a single complex variable, this is the content of Cauchy's residue theorem, which trades the contour integral for a sum over residues. We exploit a similar logic for the higher-dimensional contour integrals below.
\paragraph{\textbf{Imaginary parts of string amplitudes.}} The same idea applies to string amplitudes: one deforms $\Gamma$ so that the integral is only sensitive to the behavior of the integrand near the cusps, i.e.\ the asymptotic regions, of the complexified moduli space $\mathcal{M}_{g,n}^\CC$. At one loop, $g=1$, this deformation can be carried out in full. 

The first benchmark of this method is the computation of the imaginary part of one-loop four-point string amplitudes \cite{Eberhardt:2022zay, Banerjee:2024ibt}, which characterizes the leading absorptive behavior of strings. In this case, the contour already runs close to the boundary component of $\mathcal{M}_{1,4}^\CC$, corresponding to the pinching of a cycle of the torus. One can show that the various singular pieces that contribute to the contour integral can be identified with unitarity cuts of the string amplitude at different internal mass levels, leading to the following schematic formula,
\be 
\Im \mathcal{A}_1 = \frac{1}{2} \sum_{m_1^2,m_2^2 = 0}^{\infty} \int \d \Phi\, Q_{m_1^2,m_2^2}^2 \,\mathcal{A}_0 \times \mathcal{A}_0\ . \label{eq:unitarity-cut}
\ee
This is the standard unitarity cut, expressing $\Im \mathcal{A}_1$ as a sum of products of tree-level amplitudes.
The sum over $m_1^2$ and $m_2^2$ corresponds to the sum over possible masses on the internal legs, which are quantized to be integers. The polynomial $Q_{m_1^2,m_2^2}$ encodes the polarization sum over massive string states, efficiently computable from a generating function \cite{Baccianti:2025whd}. The integral goes over $\d \Phi$ which is the Lorentz-invariant phase space constrained by the two delta functions imposing that the two intermediate particles are on their mass shell. It is non-empty only when $s \ge (m_1+m_2)^2$, so at fixed $s$ only finitely many $(m_1, m_2)$ contribute and the sum truncates. 

In string theory, the number of states grows exponentially with the mass $m_i$. For example, to reproduce Fig.~\ref{fig:plot}, each of the two intermediate legs has $7\times 10^{15}$ states running through it. A direct unitarity cut computation would be entirely infeasible; the formula \eqref{eq:unitarity-cut} was derived using worldsheet methods that circumvent this problem.

\paragraph{\textbf{Real part.}} Even though computing the $Q_{m_1^2,m_2^2}$ polynomials is a technical feat, the general structure of \eqref{eq:unitarity-cut} is not particularly surprising. There is no similar expectation for the real part $\Re \mathcal{A}_1$. Nevertheless, after some contour manipulations, even the real part will take the form of the unitarity cut \eqref{eq:unitarity-cut}.

The required contour deformation is a generalization of Rademacher's classical work in analytic number theory \cite{Rademacher} based on the Hardy--Littlewood circle method \cite{HardyRamanujan} (their mathematical work can be interpreted as the open string one-loop partition function, see App.~\ref{app:partition-function}). The most important part of the computation concerns the modular parameter $\tau$, which characterizes the thickness of the torus and takes values in the upper half plane $\HH$. Integrals of modular objects over $\HH$ are controlled by the behavior near the cusps where $\tau$ is either an irreducible fraction $a/c$ or infinity. These cusps are naturally identified with the boundaries of the complexified moduli space:
\be 
\partial \mathcal{M}_{1,4}^\CC=\left\{\left(\tfrac{a}{c}, n_1, n_2, n_3\right) \right\}\, ,
\ee
where $0 \leq a/c < 1$ labels the $\tau$ cusp, and the $n_i$ are integers modulo $c$ and they label cusps in the coordinates $z_i$ of string operators (with $z_4$ gauge fixed to zero, say). 
The relevant contour deformation, making the $\tau$ integral sensitive only to the cusps, was worked out in \cite{Baccianti:2025gll,Baccianti:2025whd} (the analogous open string contour was introduced in \cite{Eberhardt:2023xck, Manschot:2024prc}).
Decomposing the contour in this way leads to a representation of the string amplitude as
\be 
\mathcal{A}_1=\sum_{C \in \partial \mathcal{M}_{1,4}^\CC} \mathcal{A}_1^C\ . \label{eq:string-amplitude-cusp-expansion}
\ee
Each cusp contribution $\mathcal{A}_1^C$ is itself evaluated by the same logic as the imaginary part \eqref{eq:unitarity-cut}, with extra phases. We also explain the case of the closed bosonic string partition function in App.~\ref{app:partition-function}. The resulting expression \eqref{eq:string-amplitude-cusp-expansion} computes the real and imaginary parts of $\mathcal{A}_1$ at the same time as an infinite sum. It can be truncated, depending on the required numerical precision.

\paragraph{\textbf{Advantages.}} The main advantage of \eqref{eq:unitarity-cut} and \eqref{eq:string-amplitude-cusp-expansion} over the integral representation of amplitudes is that they make the analytic structure of the string amplitude manifest. In particular, they avoid exponential cancellations between terms. Thus implementation of these formulas is efficient.

\paragraph{\textbf{Limitations.}} The sums over the masses in \eqref{eq:unitarity-cut} still make it impractical to consider large energies where the complexity of the sum over internal masses and polarizations becomes unmanageable. Convergence of the cusp sum also deteriorates as $s \to 0$. It is therefore an interesting open problem to reproduce expressions for the $\alpha'$ expansion of the amplitude from the representation \eqref{eq:string-amplitude-cusp-expansion} \cite{Green:1999pv, Green:2008uj,Broedel:2014vla, DHoker:2015wxz, Zerbini:2015rss, DHoker:2019blr, Mafra:2019ddf, Mafra:2019xms, Gerken:2019cxz, Edison:2021ebi, Claasen:2024ssh}.

\paragraph{\textbf{Numerical data.}} We evaluated the imaginary (real) part of the amplitude in the range $0 \le s \lesssim 50$ ($1 \lesssim s \lesssim 10$) using this method \cite{Baccianti:2025whd,Baccianti:2026lpc}. The real part in Fig.~\ref{fig:plot} has the cusp sum truncated at $c \leq 3$ (App.~\ref{app:amplitude}).  The amplitude has double poles at positive integers $s \in \NN$ since two internal propagators can go on-shell for these values. The coefficients of these double poles extract the mass shifts and decay widths of massive string states averaged over degeneracies. The formulas simplify significantly when specialized to integer $s$ and evaluation becomes much more efficient. All decay widths (mass shifts) in the range $1 \le s \le 70$ ($1 \le s \le 35$) have been computed using this method \cite{Baccianti:2026lpc}, see \cite{Yamamoto:1987dk, Amano:1988ht, Okada:1989sd, Mitchell:1988qe,Wilkinson:1989tb, Mitchell:1989uc, Chialva:2003hg, Pius:2014iaa, Sen:2016gqt, Bianchi:2026wts} for related computations. The data is tabulated in \cite{baccianti_2026_18242394}.

\section{String amplitudes at the extreme} \label{sec:high-energy}
We now discuss physical lessons and applications enabled by the explicit string amplitude calculations described above.
\paragraph{\textbf{Regge limit.}} A basic consistency check of \eqref{eq:unitarity-cut} comes from computing the behavior of the amplitude in the limit of large energies $s \to \infty$ with fixed momentum transfer $t$. General crossing symmetry arguments predict that the amplitude becomes mostly imaginary in this limit \cite{Caron-Huot:2017fxr}, which can be partially checked by direct numeric computation. The polynomials $Q_{m_1^2,m_2^2}$ and the leading contribution to the phase space integral can be evaluated in closed form \cite{Banerjee:2024ibt}. One recovers the classical formulas of Amati, Ciafaloni, and Veneziano \cite{Amati:1987wq, Amati:1988tn, SUNDBORG1988545}. In particular, the one-loop string amplitude, including the kinematic factor $s^4$ of App.~\ref{app:amplitude}, goes to leading order as $\mathcal{A}_1 \sim i\, F_1(t) (\log s)^{-4}s^{3+t}$, compared to $\mathcal{A}_0 \sim F_0(t) \, s^{2+2t}$ at tree level with known prefactors $F_g(t)$. Thus the Regge intercept increases by 1, while the slope halves compared to tree level. This behavior conjecturally resums into the eikonal phase \cite{Amati:1987wq,Amati:1988tn,Amati:1987uf,DiVecchia:2023frv}.

\paragraph{\textbf{Increasing the energy.}} Another interesting limit is high energy, but this time at fixed angle $\theta$. While quantum field theory breaks down at sufficiently high energy due to gravitational effects, the question continues to make sense in string theory.

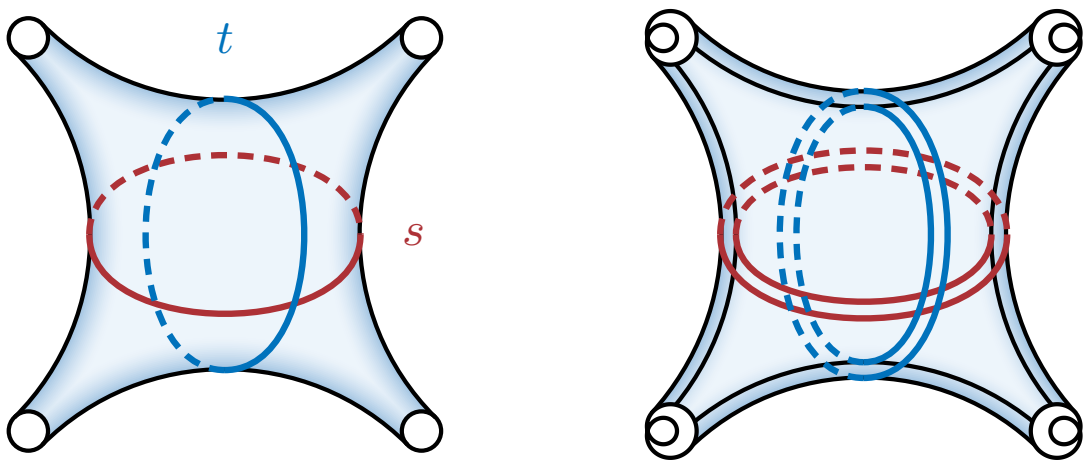
\begin{figure}
    \centering
    \colorlet{gmBase}{blob!18!white}
    \colorlet{gmEdge}{blobdark!45!blob!70!white}
    \begin{tikzpicture}[scale=1.3]
    \def\gmrim#1{%
      \foreach \k in {0,...,17} {
        \pgfmathsetmacro{\w}{12*(1-\k/18)}
        \pgfmathsetmacro{\p}{100*((\k+1)/18)^1.6}
        \draw[line width=\w pt, gmEdge!\p!gmBase] #1;
      }}
    \begin{scope}
        \def\gmedges{(-.93,1.07) to[out=-45, in=-135] (.93,1.07)
          (-.93,-1.07) to[out=45, in=135] (.93,-1.07)
          (-1.07,-.93) to[out=45, in=-45] (-1.07,.93)
          (1.07,-.93) to[out=135, in=-135] (1.07,.93)}
        \begin{scope}
        \clip
          (-1.07,-.93) to[out=45, in=-45] (-1.07,.93)
          -- (-.93,1.07) to[out=-45, in=-135] (.93,1.07)
          -- (1.07,.93) to[out=-135, in=135] (1.07,-.93)
          -- (.93,-1.07) to[out=135, in=45] (-.93,-1.07) -- cycle;
        \fill[gmBase] (-1.5,-1.5) rectangle (1.5,1.5);
        \gmrim{\gmedges}
        \end{scope}

        \foreach \x/\y in {-1/-1, 1/-1, -1/1, 1/1} {
          \draw[thick, fill=white] (\x,\y) circle (.1);
        }

        \draw[thick] \gmedges;

        \draw[very thick, Maroon] (-.69,0) to[out=-90, in=-90] (.69,0);
        \draw[very thick, Maroon, densely dashed] (-.69,0) to[out=90, in=90] (.69,0);
        \node[Maroon] at (.96,0) {$s$};
        \draw[very thick, RoyalBlue] (0,-.69) to[out=0, in=0] (0,.69);
        \draw[very thick, RoyalBlue, densely dashed] (0,-.69) to[out=180, in=180] (0,.69);
        \node[RoyalBlue] at (0,1) {$t$};
    \end{scope}

    \begin{scope}[shift={(3.25,0)}]
        \def\gmouter{(-.9,1.1) to[out=-45, in=-135] (.9,1.1)
          (-.9,-1.1) to[out=45, in=135] (.9,-1.1)
          (-1.08,-.91) to[out=48, in=-48] (-1.08,.91)
          (1.08,-.91) to[out=132, in=-132] (1.08,.91)}
        \begin{scope}
        \clip
          (-1.08,-.91) to[out=48, in=-48] (-1.08,.91)
          -- (-.9,1.1) to[out=-45, in=-135] (.9,1.1)
          -- (1.08,.91) to[out=-132, in=132] (1.08,-.91)
          -- (.9,-1.1) to[out=135, in=45] (-.9,-1.1) -- cycle;
        \fill[gmBase] (-1.5,-1.5) rectangle (1.5,1.5);
        \gmrim{\gmouter}
        \end{scope}

        \draw[thick] \gmouter;
        \draw[thick] (-.97,-1.05) to[out=45, in=135] (.97,-1.05);
        \draw[thick] (-.97,1.05) to[out=-45, in=-135] (.97,1.05);
        \draw[thick] (1.05,-.97) to[out=135, in=-135] (1.05,.97);
        \draw[thick] (-1.05,-.97) to[out=45, in=-45] (-1.05,.97);

        \foreach \x/\sx/\y in {-1/1/-1, 1/-1/-1, -1/1/1, 1/-1/1} {
          \filldraw[thick, fill=white, variable=\t, domain=0:714, samples=120, smooth cycle]
            plot({\x+\sx*(0.1+0.05*cos(.5*\t))*cos(\t)},{\y+(0.1+0.05*cos(.5*\t))*sin(\t)});
        }

        \draw[very thick, Maroon, looseness=.9] (-.65,0) to[out=-90, in=-90] (.65,0);
        \draw[very thick, Maroon, densely dashed, looseness=.9] (-.65,0) to[out=90, in=90] (.65,0);
        \draw[very thick, Maroon] (-.73,0) to[out=-90, in=-90] (.73,0);
        \draw[very thick, Maroon, densely dashed] (-.73,0) to[out=90, in=90] (.73,0);
        \draw[very thick, RoyalBlue, looseness=.9] (0,-.65) to[out=0, in=0] (0,.65);
        \draw[very thick, RoyalBlue, densely dashed, looseness=.9] (0,-.65) to[out=180, in=180] (0,.65);
        \draw[very thick, RoyalBlue] (0,-.73) to[out=0, in=0] (0,.73);
        \draw[very thick, RoyalBlue, densely dashed] (0,-.73) to[out=180, in=180] (0,.73);
    \end{scope}
\end{tikzpicture}
    \caption{The Gross--Mende saddles viewed from space-time. \textbf{Left:} the tree-level saddle, with the $s$-cycle in red and the $t$-cycle in blue. \textbf{Right:} a one-loop saddle, the double cover branched over the four punctures. Twisting along the cycles produces the phases $\mathrm{e}^{2\pi i (n_s s + n_t t)/(g+1)}$ of the on-shell action \eqref{eq:genus-g-action}.}
    \label{fig:Gross-Mende-saddles}
\end{figure}

Gross and Mende pointed out that the moduli space integral can be done via the saddle-point approximation in this limit. Saddle points correspond to classical (though possibly complex) minimal-area surfaces.
It is a daunting task to determine all saddles, find the correct multiplicities and study the implications for string scattering amplitudes. Gross and Mende identified a set of particularly simple saddles formed by covering surfaces of the tree-level worldsheet geometry, branched over the insertions of the four external strings. From the space-time perspective, the saddle surface surprisingly consists of the \emph{same} solution superimposed on itself, see Fig.~\ref{fig:Gross-Mende-saddles} for a sketch. 
This is contrary to the usual picture of higher-loop corrections, since the second picture in Fig.~\ref{fig:Gross-Mende-saddles} does not look like a typical one-loop scattering process.

The saddles represented by Fig.~\ref{fig:Gross-Mende-saddles} can correspond to many different points in $\mathcal{M}_{g,4}^\CC$. There are two sources of the additional freedom. First, for a covering surface of degree $N= g+1$, we can choose the ramification profile over the four operator insertions. This leads to order $(2g)!$ many possible covering surfaces. 
The second ambiguity was discussed in \cite{Baccianti:2026lpc}. We can cut open the tree-level sphere along the red or blue cycle, twist the left-moving modes by one unit and glue back together, and lift this operation to the covering surface, i.e.\ twist all sheets simultaneously. Repeating this procedure leads to complex saddles where the left- and right-moving modes are no longer related by complex conjugation.

The on-shell action of these geometries at genus $g$ equals
\be\label{eq:genus-g-action}
\mathcal{S}_g(\theta) = 
\frac{1}{g+1}(2s\mathcal{S}(\theta)+2\pi i n_s s+2\pi i n_t t)\,,
\ee
where the integers $n_s$ and $n_t$ depend on the choice of twists and thus can lead to oscillatory contributions. We give a proof in App.~\ref{app:classification} that these geometries exhaust the set of leading saddles.

Saddles contribute to the amplitude with a certain multiplicity. These multiplicities are hard to determine from first principles beyond tree level \cite{Yoda:2024pie}, but can be read off from the explicitly computed amplitude by disentangling different oscillatory contributions. At tree level, this is straightforward since one recognizes that the Virasoro--Shapiro amplitude contains the trigonometric prefactor $\frac{\sin(\pi t)\sin(\pi u)}{\sin(\pi s)}$, which can be expanded as follows,
\be 
\frac{2i \sin(\pi t)\sin(\pi u)}{\sin(\pi s)}=1+(\mathrm{e}^{-2\pi i t}+\mathrm{e}^{-2\pi i u}-2)\sum_{n=0}^\infty  \mathrm{e}^{2\pi i n s}\ ,
\ee
where $s+t+u$ is an even integer.
The multiplicities of the saddles can be read off from noticing that the red twist leads to the phase $\mathrm{e}^{2\pi i s}$, while the blue twist leads to $\mathrm{e}^{2\pi i t}$. In particular, we twist at most once in the blue direction. The multiplicities were also conjecturally determined in \cite{Baccianti:2026lpc} at one loop based on comparison with numerical results.

\paragraph{\textbf{Consequences for the amplitude.}} Let us come back to Fig.~\ref{fig:plot} and discuss what we have learned structurally. The $g$-loop contribution is schematically of the form $F(g)\,g_\text{s}^{2g+2} \, \exp(-\frac{2s}{g+1} \mathcal{S}(\theta))$, where the prefactor can strongly depend on the genus, but only weakly on the energy. As a consequence of the saddle-point structure, the $g$-loop contribution dominates the string amplitude in a parametric energy window where $s$ is of order $\mathcal{O}(g^2)$, see also eq.~\eqref{eq:energy-window}. For large energies, it is therefore expected that the full amplitude itself is of order
\be
\mathcal{A}(s,\theta) \sim
F\left(\sqrt{\tfrac{s\mathcal{S}(\theta)}{\log (1/g_\text{s})}}\right) \exp \left[-4\sqrt{s\, \mathcal{S}(\theta)\, \log (1/g_\text{s})}\right].
\ee
For large energies, the behavior of the amplitude therefore crucially depends on the function $F$.  If $F$ grows sub-exponentially, the exponential suppression overtakes and predicts that the amplitude behaves to leading order as $\sim \exp [ - 4\sqrt{s\, \mathcal{S}(\theta) \log (1/g_\text{s})} ]$.
On the other hand, if one assumes that $F$ grows super-exponentially, as was assumed in \cite{Mende:1989wt}, a qualitatively similar result follows, except it requires Borel resummation.
A square-root behavior emerges from the Regge theory as well \cite{Amati:1988tn, DiVecchia:2023frv}: the $r$-Reggeon cut has its slope reduced by $1/r$, so that summing over their tower at fixed angle produces a saddle at $r_\ast \propto \sqrt{s}$.

As a consequence of the presence of complex saddles, the amplitude becomes more and more erratic as we increase the energy as they contain the phases featured in \eqref{eq:genus-g-action}. For example, if we set $t=-\frac{s}{4}$ as in Fig.~\ref{fig:plot}, the oscillations have initially the tree-level period 4, but then transition into period 8 oscillations for the one-loop segment, and so on. At high energies, the amplitude will thus look essentially chaotic. It does not seem that there is a meaningful onset of chaos of the amplitude at any finite loop order. Chaos in string amplitudes at tree level with very massive external states was previously studied in \cite{Gross:2021gsj, Rosenhaus:2021xhm, Bianchi:2022mhs, Bianchi:2023uby}. 

\section{Outlook}
This Letter reports on new insights gained into the structure of string perturbation theory born from the efforts to solve a decades-old problem: computing its S-matrix. We hope the string of insights coming from our reinterpretation of moduli-space integrals as sums is far from being closed, leaving us with a number of open threads.

\paragraph{\textbf{Connections with string field theory.}} It is conceivable to obtain similar results for string amplitudes using level truncation within SFT. We challenge the SFT community to do so.

\paragraph{\textbf{Extensions.}} There are many possible extensions to other string theories (heterotic strings), compactifications or other backgrounds, higher points or open amplitudes with both open and closed string vertex operators or higher loop amplitudes. The extension to higher loops is conceptually interesting, but requires substantial generalization of the existing machinery \cite{LopesCardoso:2021aem}. We are hopeful that this approach bypasses subtleties of the non-splitness of supermoduli space $\mathfrak{M}_{g,n}^\CC$ \cite{Donagi:2013dua} since the integrand only needs to be evaluated near degenerations of $\mathfrak{M}_{g,n}^\CC$.

\paragraph{\textbf{S-matrix bootstrap.}} Another orthogonal approach to characterize the string S-matrix is via the S-matrix bootstrap. At tree level, it has been demonstrated that only a handful of properties of the amplitude are needed in order to characterize it uniquely \cite{Caron-Huot:2016icg, Chiang:2023quf, Berman:2024wyt, Cheung:2024uhn, Cheung:2024obl,Cheung:2025tbr, Elvang:2026pmc, Wan:2026pjq}. It is plausible that similar uniqueness statements can hold at higher loops or even at the non-perturbative level. Since our expressions make analyticity properties manifest, we hope that they can help to corner the string S-matrix.

\paragraph{\textbf{Connections with black hole physics.}} Our formalism for the first time gives a plausible path towards exploring string amplitudes at high energies where technical control over higher-loop contributions is needed. The saddle-point structure at high energies implies that the amplitude is dominated by graviton exchange. This approach can hopefully make contact with expectations from black hole physics. As mentioned at the end of Sec.~\ref{sec:high-energy}, we expect the amplitude to become chaotic in this regime and good control over the worldsheet saddles can in principle lead to quantitative statements about this behavior.

\section{Acknowledgments}
We thank Marco M.\ Baccianti, Pinaki Banerjee, Jeevan Chandra, Kelian H\"aring, Tom Hartman, and Filip Her\v{c}ek for collaborations on topics related to this Letter. LE is supported by the European Research Council (ERC) under the European Union’s Horizon 2020 research and innovation programme (grant agreement No
101115511). This research was supported in part by the International Centre for Theoretical Sciences (ICTS) for participating in the program Worldsheet String Theory and String Field Theory 2026 (code: ICTS/WSTSFT2026/11). The work of SM is supported by the U.S. Department of Energy, Office of Science, under Award Number DE-SC0011941.

\bibliographystyle{JHEP}
\bibliography{bib}

\clearpage
\onecolumngrid
\begin{center}
\textbf{\large Supplemental Material}
\end{center}
\vspace{1em}
\twocolumngrid

\appendix

\section{Width-corrected amplitude}\label{app:amplitude}

In this appendix, we explain how to reproduce the plot in Fig.~\ref{fig:plot}. Consider a string amplitude which admits the following expansion in perturbation theory:
\be\label{eq:A-s-theta}
\mathcal{A}(s,\theta) = \kappa^2 \left(g_\text{s}^2 \mathcal{A}_0 + g_\text{s}^4 \mathcal{A}_1 + \ldots \right)
\ee
with the prefactor
\be
\kappa^2 = \tfrac{1}{2} (2\pi)^7 \alpha'^4 = (4\pi)^7
\ee
in our conventions $\alpha' = 4$ in $D = 10$.
In practice, $\mathcal{A}_0$ is known analytically (it is the Virasoro--Shapiro amplitude) and $\mathcal{A}_1$ is only known numerically. We will keep the discussion general and not rely on any specific amplitude. 

It is thought that, up to oscillating prefactors, the amplitudes in the high-energy fixed-angle limit are exponentially suppressed as
\be
|\mathcal{A}_g(s,\theta)| \sim \frac{C_g}{s^{3+g}} \e^{-2 s \mathcal{S}(\theta)/(g+1)}\, ,
\ee
where $\mathcal{S}(\theta)$ was given in \eqref{eq:on-shell-action} and the power $s^{3+g}$ was determined in \cite{Baccianti:2026lpc}.
Assuming all constants $C_g$ are of the same order and neglecting the powers of $s$, the genus-$g$ contribution therefore dominates in the energy window
\be
g \lesssim \frac{\mathcal{S}(\theta)}{g+1} \frac{s}{\log(1/g_\text{s})} \lesssim g+2\, . \label{eq:energy-window}
\ee
For example, at $\theta = \pi/3$, we have $\mathcal{S}(\pi/3) \approx 0.56$ and the transition between tree and one-loop dominance is at $s \sim 3.6 \log(1/g_\text{s})$.

Just like unrenormalized field theory amplitudes, string theory amplitudes have multiple poles at the positions of resonances, $s = n$, for positive integers $n$. At tree level and one loop, near $s= n$ at fixed $t$ we can write
\begin{subequations}\label{eqs:Laurent-coeffs}
\begin{align}
\mathcal{A}_0(s,t) &= \frac{a_n}{s-n} + \text{regular}\, ,\\
\mathcal{A}_1(s,t) &= \frac{c_n}{(s-n)^2} + \frac{d_n}{s-n} + \text{regular}\, ,
\end{align}
\end{subequations}
where the coefficients $a_n, c_n, d_n$ are polynomials in $t$, or equivalently, polynomials in the cosine of the angle $\cos \theta$ at fixed $s=n$.
Out of these, $a_n$ and $c_n$ are already known either analytically or numerically \cite{Baccianti:2026lpc} (relative to the data tabulated in \cite{Baccianti:2026lpc}, we have $\mathcal{A}_1^{\text{here}} = 2\pi \mathcal{A}_1^{\text{there}}$). In addition, we extracted the simple-pole data $d_n$ using the package \texttt{StringQMC} \cite{Baccianti:2025whd}. The imaginary parts of $d_n$ were computed to high precision using the Baikov formula, while their real parts were computed using the Rademacher formula truncated to $c\leq 3$ or $c \leq 5$ which carries the errors quantified below, see \cite{Baccianti:2025whd} for details.

The Dyson one-particle irreducible resummation dresses the resonance mass
and its coupling.
It is important to note that each mass level $n$ contains a large number of states with different spins and the coefficients in \eqref{eqs:Laurent-coeffs} depend on the angle through $t$. Poles of the S-matrix, however, have to sit at a single complex energy, independently of the scattering angle. We therefore perform the resummation spin by spin, projecting the residue data onto partial waves first, and only then dressing the poles.

\textbf{Choice of the component.} Due to supersymmetry, all four-point amplitudes of the type II supergraviton multiplet are proportional to a single reduced amplitude $\mathcal{A}(s,\theta)$ times polarization-dependent prefactors. For the purposes of partial-wave analysis, let us focus on the charged axio-dilaton of type IIB, the complex scalar $Z$ carrying the maximal $\mathrm{U}(1)$ charge of the massless supermultiplet \cite{Guerrieri:2021ivu}. In this case, the prefactor is simply $s^4$ and the amplitude is given by
\begin{align}
\mathcal{A}_{Z}(s,\theta) &= s^4 \mathcal{A}(s,\theta) \\
&= \kappa^2 s^4 \left(g_\text{s}^2 \mathcal{A}_0 + g_\text{s}^4 \mathcal{A}_1 + \ldots \right)\, .
\end{align}
There is no massless $s$-channel pole since the $ZZ$ state has twice the maximal charge and hence $\mathcal{A}_Z$ cannot annihilate into a single graviton. We will use $\mathcal{A}_{Z}$ to project on partial waves.

\textbf{Partial waves.}
In $D=10$, we decompose $\mathcal{A}_{Z}$ into partial waves of definite spin $j$:
\be\label{eq:partial-wave}
F_j(s) = \text{PW}_j[  \mathcal{A}_{Z}(s, \theta) ]\, ,
\ee
where the partial-wave projector is
\be
\text{PW}_j[f(z)] \equiv \beta \int_{-1}^{1} \d z \, (1-z^2)^3 \, \mathcal{G}_j(z) f(z)\, .
\ee
The variable $z = \cos \theta$ is the cosine of the scattering angle.
The kernel is the Gegenbauer polynomial normalized to $\mathcal{G}_j(1)=1$,
\be
\mathcal{G}_j(z) = {}_2F_1\!\left(-j,\, j+7;\, 4;\, \tfrac{1-z}{2}\right)
\ee
and the constant $\beta = 1/[12 (16\pi)^4]$ is fixed so that partial-wave unitarity takes its standard form \cite{Correia:2020xtr}. The two incoming $Z$'s are identical bosons, so Bose symmetry restricts the projection to even spins, $F_j(s) = 0$ for odd $j$.

\paragraph{\textbf{Unitarity.}}
The associated $S$-matrix element is
\be\label{eq:Sj}
S_j(s) = 1 + i\, s^3 F_j(s)\, ,
\ee
where the power $s^{(D-4)/2} = s^3$ is again set by the $D=10$ two-particle phase space. Unitarity, $|S_j(s)| \le 1$, then bounds each partial wave,
\be\label{eq:unitarity-bound}
\Im F_j(s) \ge \frac{s^3}{2}\, |F_j(s)|^2\, ,
\ee
so that $F_j(s)$ is confined to an Argand disk of radius $1/s^3$ centered at $i/s^3$, the boundary of which corresponds to a purely elastic scattering. In particular, we have the bound
\be
s^3 |F_j(s)| \leq 2\, ,
\ee
which is necessary for unitarity, though weaker than $|S_j| \leq 1$. It is plotted in Fig.~\ref{fig:fj} and tested at resonance peaks below.

One immediate check we can make is that for $s < 1$, $ZZ$ is the only open two-particle channel, and the sum over unitarity cuts \eqref{eq:unitarity-cut} reduces to
\be
\text{Im}\, \text{PW}_{j}[\mathcal{A}_1] = \frac{1}{2} \kappa^2 s^7 \text{PW}_j[\mathcal{A}_0]^2\, .
\ee
We checked that the data presented in Figs.~\ref{fig:plot} and~\ref{fig:fj} satisfies this equality up to numerical precision.

\textbf{Dressing.}
Projecting the Laurent coefficients in \eqref{eqs:Laurent-coeffs} onto spins gives
\begin{align}
A_{n,j} &= \text{PW}_j[ a_n(t) ]\, ,\\
C_{n,j} &= \text{PW}_j[ c_n(t) ]\, ,\\
D_{n,j} &= \text{PW}_j[  d_n(t) + \tfrac{t}{n} c_n'(t) ]\, .
\end{align}
Recall that $z = \cos \theta = 1 + 2t/s$. These moments vanish identically for $j > 2(n-1)$ since the maximal spin exchanged between two $Z$'s at level $n$ is $2(n-1)$.

Suppose that a single state of spin $j$ at level $n$ couples to two $Z$'s. This is the case for $n \leq 3$ and, at every level, for the leading trajectory $j = 2(n-1)$. This result follows from the SO(9) content of the first massive levels \cite{Hanany:2010da}, since two massless multiplets couple only to supermultiplets whose left- and right-moving vacua are symmetric traceless tensors.

Close to the $n$-th resonance pole, the dressed partial waves take the form:
\be\label{eq:F-j}
s^3 F_j(s) = \frac{N_{n,j}(s)}{s - n - \Sigma_{n,j}(s)} + \text{regular}\, ,
\ee
where the self-energy $\Sigma_{n,j}$ comes from the resummation of one-particle irreducible diagrams and $N_{n,j}$ is the associated numerator. They admit the perturbative expansion:
\begin{align}
N_{n,j} &= g_\text{s}^2 N_{n,j}^{(1)} + g_\text{s}^4 N_{n,j}^{(2)} + \mathcal{O}(g_\text{s}^6)\,, \\
\Sigma_{n,j} &= g_\text{s}^2 \Sigma_{n,j}^{(1)} + g_\text{s}^4 \Sigma_{n,j}^{(2)} + \mathcal{O}(g_\text{s}^6)\, .
\end{align}
Expanding \eqref{eq:F-j} in the coupling $g_\text{s}$ at fixed $s \neq n$, we thus get
\be
s^3 F_j(s) = g_\text{s}^2 \frac{N_{n,j}^{(1)}}{s - n} + g_\text{s}^4 \left[ \frac{N_{n,j}^{(1)} \Sigma_{n,j}^{(1)}}{(s-n)^2} + \frac{N_{n,j}^{(2)}}{s-n} \right] + \mathcal{O}(g_\text{s}^6) + \text{reg.}
\ee
On the other hand, the expression coming from \eqref{eq:A-s-theta} and  \eqref{eqs:Laurent-coeffs} after partial wave expansion is
\be
\frac{F_j(s)}{\kappa^2 s^4} = g_\text{s}^2  \frac{A_{n,j}}{s-n} + g_\text{s}^4 \left[ \frac{ C_{n,j}}{(s-n)^2} + \frac{D_{n,j}}{s-n} \right] + \mathcal{O}(g_\text{s}^6) + \text{reg.}
\ee
Matching the Laurent expansions of both expressions around $s=n$ gives
\begin{subequations}
\begin{gather}\label{eq:N-Sigma}
N_{n,j}^{(1)}(n) = \kappa^2 n^7 A_{n,j}\,, \qquad \Sigma_{n,j}^{(1)}(n) = \frac{C_{n,j}}{A_{n,j}}\, , \\
N_{n,j}^{(2)}(n) + [N_{n,j}^{(1)} \Sigma_{n,j}^{(1)}]'(n) = \kappa^2 n^7 \left( D_{n,j} + \frac{7}{n} C_{n,j} \right)\, .
\end{gather}
\end{subequations}
Note that $A,C,D$ are constants while $N,\Sigma$ are functions of $s$.

\textbf{Leading order shifts.}
To identify the pole of \eqref{eq:F-j}, we have to solve the equation $s_{n,j} = n + \Sigma_{n,j}(s_{n,j})$. With $\Sigma_{n,j}^{(1)}$ given by \eqref{eq:N-Sigma}, we thus get
\be
s_{n,j} = n + g_\text{s}^2 \frac{C_{n,j}}{A_{n,j}} + \mathcal{O}(g_\text{s}^4)
\ee
Its real and imaginary parts give the renormalized mass $m_{n,j}$ and the width $\Gamma_{n,j}$ according to
\be\label{eq:m-Gamma}
s_{n,j} = m_{n,j}^2 - \frac{i}{2}\Gamma_{n,j}\, .
\ee
From here, we can read off the leading approximations:
\begin{subequations}\label{eq:spectrum}
\begin{align}
m_{n,j}^2 &= n + g_\text{s}^2\, \frac{\text{Re}\, C_{n,j}}{A_{n,j}} + \mathcal{O}(g_\text{s}^4)\, ,\\
\Gamma_{n,j} &= -2 g_\text{s}^2  \frac{\text{Im}\,C_{n,j}}{A_{n,j}} + \mathcal{O}(g_\text{s}^4)\, .\label{eq:Gamma}
\end{align}
\end{subequations}
If several states of spin $j$ at level $n$ couple to two $Z$'s, the quantity $C_{n,j}/A_{n,j}$ is the average of their complex mass shifts weighted by their residues. This happens starting at $n=4$, where two multiplets couple at tree level for $j=0$, three for $j=2$, and two for $j=4$. The one-loop mass matrix can mix them with further multiplets of the same quantum numbers. In those cases, the single-pole form of the partial wave \eqref{eq:F-j} is an approximation averaging over all such degenerate states.

The terms of order $g_\text{s}^4$ involve the two-loop self-energy $\Sigma_{n,j}^{(2)}$, and we keep the mass at order $g_\text{s}^2$. For the width, we will show that unitarity fixes the order $g_\text{s}^4$ partial widths into $ZZ$ using only one-loop data. An extra assumption about the other decay channels will give us the total two-particle width through order  $g_\text{s}^4$.

\textbf{Higher-order corrections.}
The residue of \eqref{eq:F-j} at the pole is $N_{n,j}(s_{n,j})/[1 - \Sigma_{n,j}' (s_{n,j})]$. Expanding it around $s = n$ with $s_{n,j} = n + g_\text{s}^2 \Sigma_{n,j}^{(1)}(n) + \mathcal{O}(g_\text{s}^4)$ and using the matching conditions \eqref{eq:N-Sigma}, we find
\begin{align}\label{eq:residue}
\Res_{s=s_{n,j}} [s^3 F_j] &= g_\text{s}^2 N^{(1)}(n) \\
& \quad+ g_\text{s}^4 [N^{(2)}(n) + (N^{(1)} \Sigma^{(1)})'(n)] + \mathcal{O}(g_\text{s}^6) \nn\\
&= \kappa^2 n^7 g_\text{s}^2 \left[ A_{n,j} {+} g_\text{s}^2 \left( D_{n,j} {+} \frac{7}{n} C_{n,j} \right) {+} \mathcal{O}(g_\text{s}^4) \right]\! . \nn
\end{align}
The residue at the dressed pole is therefore the simple-pole coefficient of the fixed-order expansion, including the term
$7 C_{n,j} /n$ that comes from the factor $s^7$.
Suppose first that $ZZ$ is the only open channel near every $s = n$, so that unitarity is saturated there, meaning that
\be
|S_j| = |1 + i s^3 F_j(s)|  = 1 \, .
\ee
A pole at $s = s_{n,j}$ therefore comes with a zero at the complex-conjugate $s = s_{n,j}^\ast$ and we can write
\be
S_j(s) = \hat{S}_{j}(s) \frac{s - s_{n,j}^\ast}{s - s_{n,j}} = \hat{S}_j(s) \left( 1 - \frac{i \Gamma_{n,j}}{s - s_{n,j}} \right)\, ,
\ee
where $\hat{S}_j$ is a unimodular function for real $s$, which is non-singular and non-zero at $s = s_{n,j}$. Matching with \eqref{eq:residue}, we find
\be\label{eq:Res-snj}
\Res_{s = s_{n,j}} [s^3 F_j] = - \Gamma_{n,j} \hat{S}_j(s_{n,j}) \, .
\ee
We already established that $\Gamma_{n,j} = \mathcal{O}(g_\text{s}^2)$. In addition, we can write $\hat{S}_j = \e^{2i \hat{\delta}}$ and hence $|\hat{S}_j(s)| = \e^{-2 \text{Im} \hat{\delta}_j(s)}$, where the phase shift $\hat\delta_j$ acquires an imaginary part only off the real axis. Expanding in the imaginary part using \eqref{eq:m-Gamma}, we thus get
\be
\hat{\delta}_j(s_{n,j}) = \hat{\delta}_j(m_{n,j}^2) - \frac{i}{2} \Gamma_{n,j} \hat{\delta}_j' (m_{n,j}^2) + \ldots
\ee
Since $\hat\delta_j = \mathcal{O}(g_\text{s}^2)$, Cauchy's estimate together with analyticity of the order-$g_\text{s}^2$ part of $\hat{\delta}_j$ on a disk of radius $\mathcal{O}(1)$ around $s=n$ tells us that likewise $\hat{\delta}_j' (m_{n,j}^2) = \mathcal{O}(g_\text{s}^2)$. The disk contains no other pole of $S_j$ because a single state couples and the thresholds inside it, including the one at $s_\text{th}=n$, open as $(s - s_\text{th})^{7/2}$ or faster in $D=10$ \cite{Eberhardt:2022zay}, so that they do not enter at this order. Altogether, we have
\be
|\hat{S}_{j}(s_{n,j})| = \e^{ \Gamma_{n,j} \hat{\delta}_j' (m_{n,j}^2) + \ldots} = 1 + \mathcal{O}(g_\text{s}^4)\, .
\ee
This result allows us to simplify \eqref{eq:Res-snj} into
\begin{align}
\Gamma_{n,j}^{\text{el}} &= \left| \Res_{s = s_{n,j}} [s^3 F_j] \right| + \mathcal{O}(g_\text{s}^6)  \\
&= \kappa^2 n^7 g_\text{s}^2 \left[ |A_{n,j}| - g_\text{s}^2\, \text{Re}\left( D_{n,j} {+} \frac{7}{n}  C_{n,j} \right) + \mathcal{O}(g_\text{s}^4) \right]. \nn
\end{align}
Here, we included the superscript ${}^\text{el}$ to remember that we only computed contributions from the elastic channel. When inelastic contributions enter, we still define the elastic width as the absolute value of the residue. We used $|{-1} + g_\text{s}^2 z| = 1 - g_\text{s}^2 \text{Re}\, z + \mathcal{O}(g_\text{s}^4)$ and $A_{n,j}<0$.

\begin{figure}
    \centering
    \includegraphics[width=\columnwidth]{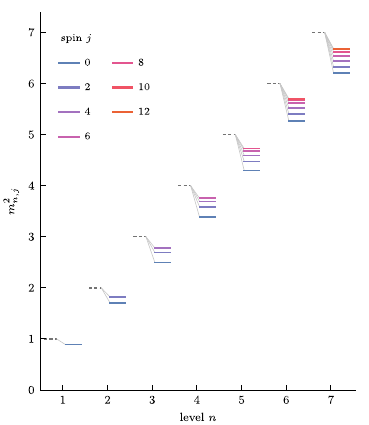}
    \caption{String spectrum $m_{n,j}^2$ after adding one-loop corrections \eqref{eq:spectrum} with $g_\text{s} = 0.2$. The fine-structure splittings $m_{n,j}^2 - n$ are magnified $20$ times for visibility, with lower spins having lower mass. For $n\geq 4$, the entries below the leading trajectory are averages over several degenerate states.}
    \label{fig:fine-structure}
\end{figure}

The elasticity factor, which is the branching ratio for the elastic channel, equals
\be
x_{n,j} = \frac{\Gamma_{n,j}^{\text{el}}}{\Gamma_{n,j}} = \frac{\kappa^2 n^7 A_{n,j}^2}{2\, \text{Im}\, C_{n,j}} + \mathcal{O}(g_\text{s}^2)\,,
\ee
and must satisfy $0 \leq x_{n,j} \leq 1$. We have $x_{1,0} = 1$ at leading order since the elastic channel is the only two-particle channel open at $(n,j) = (1,0)$.  Partial widths that first appear at order $g_\text{s}^4$, such as the decay into three massless
particles, have no leading-order part that could share the relative correction, and the width below omits them at every
level.  We will use the elasticity factor to extrapolate $\Gamma_{n,j}$ for $n > 1$, to have the same relative correction as the elastic width. In other words, the assumption is that $x_{n,j}$, the elasticity within the two-particle channels, does not have an order $g_\text{s}^2$ correction. We have
\begin{align}\label{eq:spectrum-widths}
\Gamma_{n,j} &= \frac{\Gamma_{n,j}^{\text{el}}}{x_{n,j}} \\
&= 2 g_\text{s}^2 \frac{\Im\, C_{n,j}}{A_{n,j}^2} \left[ |A_{n,j}| - g_\text{s}^2\, \text{Re}\left( D_{n,j} {+} \frac{7}{n} C_{n,j} \right) \right]. \nn
\end{align}
The correction factor combines: (i) wave-function renormalization of the string states which is the same for all channels, (ii) vertex corrections, (iii) phase space at the shifted mass. The assumption is that (ii) and (iii) give the same relative corrections for all channels. At $g_\text{s} = 0.2$, the relative size of the order $g_\text{s}^4$ term is $8.6\%$ at $(n,j) = (2,0)$ and $56\%$ at $(10,0)$, so that the expansion of the width in $g_\text{s}^2$ is not entirely controlled at the upper levels in Fig.~\ref{fig:plot} and hence included in the error bands. 
Fig.~\ref{fig:fine-structure} shows the fine structure of the string spectrum computed using these formulas.

\paragraph{\textbf{Regularization.}}
Dressing each $(n,j)$ pair gives the width-corrected partial waves
\begin{align}\label{eq:resummed-fj}
f_j(s) = F_{j}^{\leq 1}(s) + \kappa^2 s^4 g_{\text{s}}^2 &\!\!\! \sum_{n = 1 + \frac{j}{2}}^{\infty} \chi_n \Bigg[ \frac{ A_{n,j} + g_{\text{s}}^2 D_{n,j}}{s - m_{n,j}^2 + \frac{i}{2} \Gamma_{n,j}} \nn\\
& -  \frac{ g_{\text{s}}^2 C_{n,j} }{(s-n)^2} - \frac{ A_{n,j} + g_{\text{s}}^2 D_{n,j} }{s-n} \Bigg].
\end{align}
This is the formula used to plot Fig.~\ref{fig:plot} (after transforming back to the $\theta$ variable) and Fig.~\ref{fig:fj}.
Here we simply subtracted the double and simple poles in the second line and replaced them with the Breit--Wigner resummed values in the first line. $F_{j}^{\leq 1}(s)$ denotes the one-loop truncation of the partial wave. For Fig.~\ref{fig:fj}, we computed its real part with \texttt{StringQMC} by including the projection \eqref{eq:partial-wave} in the Monte Carlo integration, with the cusp sum truncated at $c \leq 5$ for $0.125 \leq s \leq 3.5$ and its imaginary part in the same way from the unitarity cuts \eqref{eq:unitarity-cut}.

The $\chi_n(s)$ is a bump function, say, a Gaussian $\chi_n(s) = \e^{-(s-n)^2/(2\sigma^2)}$ with width $\sigma = 0.5$. The choice of $\chi_n$ enters the dressed partial waves \eqref{eq:resummed-fj} at $\mathcal{O}(g_\text{s}^6)$ away from the poles, since the subtraction cancels it through $\mathcal{O}(g_\text{s}^4)$. We checked that the peak heights of Fig.~\ref{fig:plot} move by at most $0.4\%$ for $\sigma \in [0.4, 0.6]$ and at most $3.2\%$ for $\sigma \in [0.25, 1]$. Below $s = 4$, it is at most $1.8\%$ for $\sigma \in [0.4,0.6]$ and $9.1\%$ for $\sigma \in [0.25,1]$.

\textbf{Examples.}
Let us illustrate it analytically for the peaks in Fig.~\ref{fig:fj} near integer values of $s$.
At $s = m_{n,j}^2$, the Breit--Wigner term of \eqref{eq:resummed-fj} equals $-2i/\Gamma_{n,j}$ times its residue at the pole, up to a factor $(m_{n,j}^2/s_{n,j})^7$ that changes only its phase at order $g_\text{s}^2$. This residue is \eqref{eq:residue} and its modulus is the elastic width $\Gamma_{n,j}^\text{el}$. Since $A_{n,j} < 0$, the term is imaginary up to corrections of relative order $g_\text{s}^2$. The rest of $s^3 f_j$ is real at order $g_\text{s}^2$, so it changes the peak height only at order $g_\text{s}^4$. With the width \eqref{eq:spectrum-widths}, the peak height is therefore
\begin{align}
\big| m_{n,j}^6\, f_j(m_{n,j}^2) \big| &= \frac{2\, \Gamma_{n,j}^\text{el}}{\Gamma_{n,j}} + \mathcal{O}(g_\text{s}^4) \nn\\
&= \kappa^2 n^7 \frac{A_{n,j}^2}{\Im C_{n,j}} + \mathcal{O}(g_\text{s}^4)\, ,\label{eq:resonance-peak}
\end{align}
which is twice the elasticity factor $x_{n,j}$. The order-$g_\text{s}^2$ corrections of the residue and of $m_{n,j}^{14}$ cancel against that of the width, so the peak height is independent of the string coupling up to $\mathcal{O}(g_\text{s}^4)$. The computed peaks in Fig.~\ref{fig:fj} lie within about $0.6\%$ of this value, except for the peak $(n,j)= (3,0)$, which lies about $2.4\%$ below it.

As an example, consider $n=1$, which has $a_1 = -1$ and $\text{Im}\, c_1 = \pi^3/105$ \cite{Baccianti:2026lpc}, giving
\begin{align}
A_{1,0} &= \text{PW}_0[-1] = -\tfrac{32}{35} \beta \, ,\\
\text{Im}\, C_{1,0} &= \text{PW}_0[\tfrac{\pi^3}{105}] = \tfrac{32}{35} \times \tfrac{\pi^3}{105} \beta\, .
\end{align}
Recall that $\kappa^2 = (4\pi)^7$ and $\beta = 1/[12 (16\pi)^4]$.
Plugging these values into \eqref{eq:resonance-peak}, we obtain, up to $\mathcal{O}(g_\text{s}^4)$,
\be
|m_{1,0}^6\, f_0(m_{1,0}^2)| = (4\pi)^7 \cdot \frac{1}{12 (16\pi)^4} \cdot \frac{32}{35} \cdot \left(\frac{\pi^3}{105}\right)^{-1} = 2\, ,
\ee
which saturates unitarity, see Fig.~\ref{fig:fj}.
The computed peak in Fig.~\ref{fig:fj} is $1.9998$. The decay into three massless particles, which $f_0$ omits, lowers the exact peak by $2\Gamma^{3\text{-body}}_{1,0}/\Gamma_{1,0}$, a relative effect of order $g_\text{s}^2$.

Another example at $n=2$ uses $a_2 = -\frac{1}{4}(1+t)^2$ and $\text{Im}\, c_2 = \pi^3 [207 (1+t)^2 + 65]/83160$ \cite{Baccianti:2026lpc}. On the $n=2$ resonance $t = z-1$, so $a_2 = -\frac{1}{4} z^2$ and $\text{Im}\, c_2 = \pi^3 (207 z^2 + 65)/83160$. Both are even quadratics in $z$, so only $j = 0$ and $j = 2$ survive. With $\mathcal{G}_0 = 1$ and $\mathcal{G}_2 = \frac{1}{8}(9z^2 - 1)$, we get
\begin{align}
A_{2,0} &= -\tfrac{8}{315}\, \beta\, , & \text{Im}\, C_{2,0} &= \tfrac{32 \pi^3}{33075}\, \beta\, ,\\
A_{2,2} &= -\tfrac{16}{3465}\, \beta\, , & \text{Im}\, C_{2,2} &= \tfrac{184 \pi^3}{4002075}\, \beta\, .
\end{align}
The peak heights are, up to $\mathcal{O}(g_\text{s}^4)$,
\begin{align}
\left| m_{2,0}^6 f_0(m_{2,0}^2) \right| &= \tfrac{16}{9} \approx 1.78\, , \\
\left| m_{2,2}^6 f_2(m_{2,2}^2) \right| &= \tfrac{256}{207} \approx 1.24\, .
\end{align}
Neither saturates the unitarity bound, because a state at level $2$ can also decay into a massless state and a level-$1$ state, see Fig.~\ref{fig:fj}. Since $a_{n} = -[(t+1)_{n-1}]^2 / (n!)^2$ are known in closed form and $\text{Im}\, c_n$ have been computed analytically up to $n = 70$ \cite{Baccianti:2026lpc}, one can derive similar results for higher levels and spins, e.g.,
\be
|m_{70,70}^6\, f_{70} (m_{70,70}^2)| \approx 2.3 \cdot 10^{-3}\, .
\ee
The peak heights decrease with spin only for $n\leq 4$: at $n=5$, they are $0.80$ for $j=2$ and $0.79$ for $j=4$. The residues $|A_{n,j}|$ decrease with spin at every level $n \leq 70$.

\section{Bosonic string partition function}\label{app:partition-function}
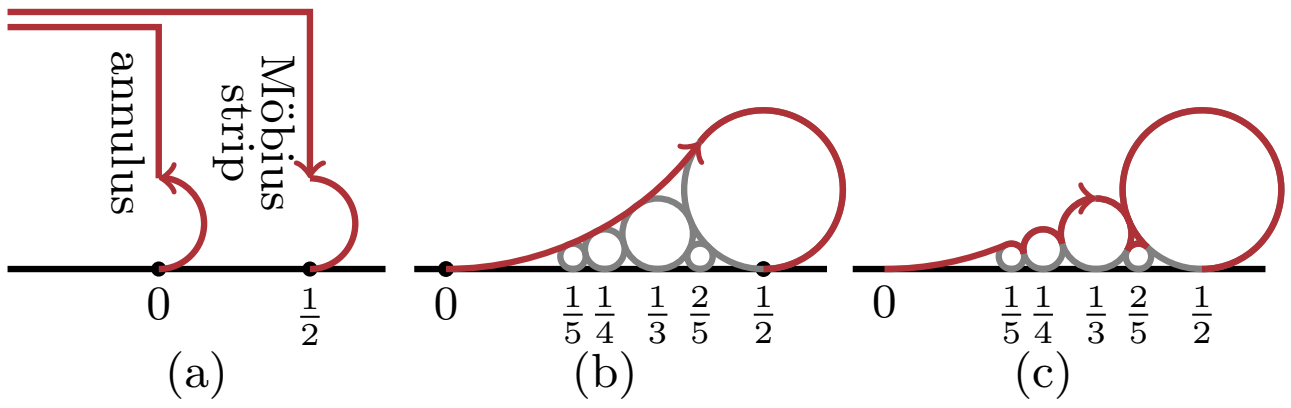
\begin{figure}
    \centering
    \begin{tikzpicture}
    \begin{scope}
        \draw[very thick] (-1,0) to (1.5,0);
        \fill[very thick] (0,0) circle (.05) node[below] {$0$};
        \fill[very thick] (1,0) circle (.05) node[below] {$\frac{1}{2}$};
        \draw[Maroon, very thick,->] (0,0) arc (-90:90:.3);
        \draw[Maroon, very thick] (1,0) arc (-90:90:.3);
        \draw[Maroon, very thick] (0,.6) to (0,1.6) to (-1,1.6);
        \draw[Maroon, very thick,->] (-1,1.7) to (1,1.7) to (1,.6);
        \node[rotate=-90] at (-.2,.9) {annulus};
        \node[rotate=-90, align=center] at (.63,.9) {M\"obius \\ [-3pt]strip};
    \end{scope}
    \begin{scope}[shift={(1.9,0)}, scale=4.2]
  \draw[very thick] (-0.05,0) -- (0.6,0);
  \fill[very thick] (0,0) circle (.0125) node[below] {$0$};
  \fill[very thick] (.5,0) circle (.0125);

  \foreach \p/\q in {1/2, 1/3, 1/4, 2/5, 1/5}{
    \pgfmathsetmacro{\rad}{1/(2*\q*\q)}
    \pgfmathsetmacro{\xc}{\p/\q}
    \draw[very thick,gray] (\xc,\rad) circle (\rad);
    \node[below,black] at (\xc,0) {$\frac{\p}{\q}$};
  }

  \draw[Maroon,very thick,->]
    (0,0) arc[start angle=270, end angle=323.1301, radius=0.5];
  \draw[Maroon,very thick]
    (0.4,0.2) arc[start angle=143.1301, end angle=-90, radius=0.125];
\end{scope}
\begin{scope}[shift={(4.8,0)}, scale=4.2]
    \draw[very thick] (-0.05,0) -- (0.6,0);
  \fill (0,0)  circle (0.004) node[below] {$0$};
  \fill (0.5,0) circle (0.004);

  \foreach \p/\q in {1/2, 1/3, 1/4, 2/5, 1/5}{
    \pgfmathsetmacro{\rad}{1/(2*\q*\q)}
    \pgfmathsetmacro{\xc}{\p/\q}
    \draw[very thick,gray] (\xc,\rad) circle (\rad);
    \node[below,black] at (\xc,0) {$\frac{\p}{\q}$};
  }

  \draw[Maroon,very thick,->]
    (0,0)        arc[start angle=270,     end angle=292.620, radius=0.5]
                 arc[start angle=112.620, end angle=12.684,  radius=0.02]
                 arc[start angle=192.684, end angle=16.260,  radius=0.03125]
                 arc[start angle=196.260, end angle=90,      radius=0.0555556];
  \draw[Maroon,very thick]
    (0.333333,0.111111)
                 arc[start angle=90,      end angle=-28.073, radius=0.0555556]
                 arc[start angle=151.927, end angle=46.397,  radius=0.02]
                 arc[start angle=226.397, end angle=-90,     radius=0.125];
\end{scope}
    \node at (0.25,-0.7) {(a)};
    \node at (2.95,-0.7) {(b)};
    \node at (5.85,-0.7) {(c)};
    \end{tikzpicture}
    \caption{Integration contour for the open string partition function. (a)~After the $i\varepsilon$ prescription, the annulus ($\tau\in i\RR_{\ge0}$) and M\"obius-strip ($\tau\in\frac{1}{2}+i\RR_{\ge0}$) contours are deformed near their endpoints. (b)~The two contours are merged and the Ford circles $C_{a/c}$ (gray), tangent to the real axis at $\frac{a}{c}$ with radius $\frac{1}{2c^2}$, are drawn. (c)~The contour $\Gamma_5$, tracing all Ford circles with denominator $c\le 5$; as $n\to\infty$ it wraps every $C_{a/c}$ with $0<\frac{a}{c}\le\frac{1}{2}$ exactly once.}
    \label{fig:open-string-partition-function-contour}
\end{figure}

Let us exemplify the contour deformation mentioned in Sec.~\ref{sec:trading-integrals-for-sums} in the simple case of the one-loop partition function of both the open and closed bosonic string.
\paragraph{\textbf{Open string.}} Both the annulus and the M\"obius strip amplitudes contribute to the open string one-loop partition function. Provided that we choose the gauge group formed by the Chan--Paton indices to be $\mathrm{SO}(2^{13})$, the dilaton tadpole cancels and the two contributions can be combined into a single integral of the form \cite{Douglas:1986eu, Weinberg:1987ie, Marcus:1986cm}
\be 
\int_{\Gamma} \frac{\d \tau}{\eta(\tau)^{24}}\ .
\ee
For the annulus, $\tau$ runs over the positive imaginary axis, $\tau \in i \RR_{\ge 0}$; for the M\"obius strip, $\tau \in \frac{1}{2}+i \RR_{\ge 0}$. After applying the $i \varepsilon$ prescription, the contour gets modified near the endpoints as displayed in the left drawing of Fig.~\ref{fig:open-string-partition-function-contour}. The contours can be merged and deformed to the second figure where we also drew the so-called Ford circles $C_{a/c}$~\cite{Ford1938} --- these are circles touching the real axis at rational points $\frac{a}{c}$ and which have radius $\frac{1}{2c^2}$. One then deforms the contour further to the contour $\Gamma_n$, that traces along all the Ford circles whose denominator is at most $n$. For example, the right figure of Fig.~\ref{fig:open-string-partition-function-contour} displays $\Gamma_5$. As $n \to \infty$, the procedure converges and the contour becomes $\Gamma_\infty$ for which the contour integral runs around all the Ford circles $C_{a/c}$ with $0<\frac{a}{c} \le \frac{1}{2}$ precisely once.

The main point of this procedure is that the integral around a Ford circle can be evaluated in closed form. This is because the Ford circle can be made arbitrarily small, so only the polar term $q^{-1}=\mathrm{e}^{-2\pi i \tau}$ of the expansion $\eta(\tau)^{-24}=q^{-1}+24+\dots$ survives---the regular terms are holomorphic inside the circle and integrate to zero. Accounting also for the modular weight $\eta(\frac{a \tau+b}{c \tau+d})^{24}=(c \tau+d)^{12} \eta(\tau)^{24}$ to map each $C_{a/c}$ to $C_\infty$, and picking up the residue at the order-14 pole $\tau=-\frac{d}{c}$, we obtain
\begin{align}
    \int_\Gamma \frac{\d \tau}{\eta(\tau)^{24}}&=\sum_{c=1}^\infty \sum_{\begin{subarray}{c} a=1 \\ (a,c)=1 \end{subarray}}^{c/2} \int_{C_{a/c}} \frac{\d \tau}{\eta(\tau)^{24}}\\
    &=\sum_{c=1}^\infty \sum_{\begin{subarray}{c} a=1 \\ (a,c)=1 \end{subarray}}^{c/2} \int_{C_\infty} \frac{\d \tau}{(c \tau+d)^{14} \eta(\tau)^{24}} \\
    &=2\pi i \sum_{c=1}^\infty \sum_{\begin{subarray}{c} a=1 \\ (a,c)=1 \end{subarray}}^{c/2} \Res_{\tau=-\frac{d}{c}} \frac{ \mathrm{e}^{-2\pi i \tau}}{(c \tau+d)^{14}} \\
    &=\sum_{c=1}^\infty\sum_{\begin{subarray}{c} a=1 \\ (a,c)=1 \end{subarray}}^{c/2} \frac{(2\pi)^{14}\, \mathrm{e}^{\frac{2\pi i d}{c}}}{13! \,c^{14}}\ , \label{eq:open-string-partition-function-Rademacher}
\end{align}
where $d=a^*$ is the modular inverse of $a \bmod c$, i.e.\ satisfies $ad=1 \bmod c$. We used that all Ford circles are modular transforms of each other and we can map the Ford circle $C_{\infty}$ (that is a horizontal line) in particular to $C_{a/c}$ by the modular transformation $\tau \mapsto \frac{a \tau+b}{c \tau+d}$. Thus we succeeded in converting the integral into an infinite sum. This is the classical Rademacher expansion of the Fourier coefficients of $\eta(\tau)^{-24}$~\cite{Rademacher,RademacherZuckerman}.
\paragraph{\textbf{Closed string.}} A similar procedure can be applied for the closed string, although its derivation is considerably more intricate, requiring a two-dimensional contour deformation. The following general statement was derived in \cite{Baccianti:2025gll},
\begin{multline} 
\Re \int_\Gamma \d^2 \tau \, f(\tau,\tilde{\tau})=\sum_{c=1}^\infty \sum_{\begin{subarray}{c}
    a=0 \\ (a,c)=1
\end{subarray}}^{c-1} \int_{C_\infty} \d \tau \int_{C_{a/c}} \d \tilde{\tau} \\ \times \bigg[ \frac{i}{12} \Big(\tau-\tilde{\tau}+\frac{2a}{c}\Big)-i s(a,c) \bigg]\, f(\tau,\tilde{\tau})\ .  \label{eq:modular-integral-Rademacher}
\end{multline}
Here, $\tau$ and $\tilde{\tau}=-\bar{\tau} \in \HH$ parametrize the complexified torus moduli space. The contour $\Gamma$ is the $i \varepsilon$-deformed contour over the fundamental domain of the torus moduli space. The function $f$ is only assumed to be parity symmetric and to satisfy certain boundedness conditions (that ensure absolute convergence of the sum), as well as to be modular covariant in order for the integral to be independent of the choice of fundamental domain. Finally, $s(a,c)$ is a Dedekind sum,
\be
s(a,c) := \sum_{k=1}^{c-1} \bigg(\!\!\! \bigg( \frac{k}{c} \bigg)\!\!\!\bigg)
\bigg(\!\!\! \bigg(\frac{ak}{c} \bigg)\!\!\!\bigg)\ , \quad (\!(x)\!):=x-\lfloor x \rfloor -\frac{1}{2}\ . \label{eq:definition-Dedekind-sum}
\ee
The derivation of \eqref{eq:modular-integral-Rademacher} is elementary, but requires many contour deformations. The RHS only involves integrals over Ford circles. These can be computed in closed form because they are only sensitive to singular (polar) pieces of the integrand as in the open string case above.

For the case $f(\tau,\tilde{\tau})=(\Im \tau)^{-14} |\eta(\tau)^{-24}|^2$ with $\Im \tau=\frac{\tau+\tilde{\tau}}{2i}$ relevant to the bosonic closed string partition function, we obtain
\begin{multline}
\Re \int_\Gamma \frac{\d^2 \tau}{(\Im \tau)^{14} |\eta(\tau)^{24}|^2}=\frac{(4\pi)^{15}}{24 \cdot 13!} \sum_{c=1}^\infty \sum_{\begin{subarray}{c} a=0 \\ (a,c)=1 \end{subarray}}^{c-1} \frac{\e^{2\pi i \frac{a+a^\ast}{c}}}{c^2} \\
\times \bigg[
12 i c \, 
 s(a,c) J_{13}(\tfrac{4\pi}{c})  + J_{12}(\tfrac{4\pi}{c})-J_{14}(\tfrac{4\pi}{c})  \bigg]\ ,\label{eq:closed-string-partition-function-Rademacher}
\end{multline}
where $J_\nu(x)$ denotes the Bessel function of the first kind.

\paragraph{\textbf{Efficiency.}} Equations \eqref{eq:open-string-partition-function-Rademacher} and \eqref{eq:closed-string-partition-function-Rademacher} are mostly interesting for theoretical purposes. Evaluating the sum is more efficient than the numerical evaluation of the integral, but not dramatically so. The real power of the method shows once one considers the full string amplitude.

\section{Classification of saddles} \label{app:classification}
In this appendix, we show that the complex Gross--Mende saddles exhaust the set of saddles of the worldsheet integrals with minimal action. We restrict to 2-to-2 scattering. We will first also restrict to real saddles and generalize the argument to complex saddles in the end.

\paragraph{\textbf{Setup.}} Let $p_1,\dots,p_4$ be the set of external momenta satisfying $p_j^2=0$. We will assume that the momenta are generic, i.e.\ that they span a 3-dimensional space. We will thus take the target space to be $\RR^{1,2}$. We will use a mostly plus metric on $\RR^{1,2}$ and set $s=-(p_1+p_2)^2$, $t=-(p_1+p_4)^2$.
The classical solution for $X$ can be expressed as $X=\sum_i p_i \,G(z,z_i)$, where $G(z,z_i)$ is the Green's function for the Laplacian on the surface $\Sigma$. We will denote in the following $\omega:=\partial X$. It is a vector-valued meromorphic differential on $\Sigma$ with simple poles at $z_i$ and residues $p_i$. Moreover, since it has a primitive $X$, it satisfies $\Re \oint_\gamma \omega = \frac{1}{2}\oint_\gamma (\omega+\bar \omega)=\frac{1}{2}\oint_\gamma \d X=0$ for any closed curve. This characterizes $\omega$ uniquely. The classical worldsheet action is $S=\frac{i}{2\pi}\int_\Sigma \omega \cdot \wedge \bar{\omega}$, where $\cdot$ is the Lorentzian inner product and the $i$ is needed to make it real. The integral is well-defined because $p_j^2=0$ implies that the singular pieces of the form $|z-z_j|^{-2}$ are absent in $\omega \cdot \wedge \bar{\omega}$.

Since the variation of the action with respect to the moduli defines the classical stress tensor, the saddle-point equations in moduli space read $T=(\partial X)^2=\omega^2=0$, i.e.\ $\omega$ becomes null on the saddle point.
\paragraph{\textbf{A covering map.}} Suppose now that $\omega$ describes a saddle point. We can projectivize $\omega$ and view $[\omega]$ as a map into the complex projective space $\PP^2$. This is well-defined because the ratios of entries of $\omega$ are meromorphic functions. Since $\omega \cdot \omega=0$, the image lands moreover in the null cone $N=\{\lambda \in \PP^2 \mid \lambda \cdot \lambda=0 \} \cong \PP^1$. Thus, we can define the holomorphic map $f=[\omega]:\Sigma \longrightarrow \PP^1$. Notice that $f(z_i)=\lambda_i :=[p_i]$. Since we assumed the momenta to be generic, $f$ cannot be the constant map. 

Let us compute the degree $d$ of this map. For this, fix some generic vector $v \in \CC^3$ and consider $v \cdot \omega$. This is a meromorphic differential on the surface with simple poles at $z_i$, i.e.\ a section of $K(\sum_i z_i)$ with $K$ the canonical line bundle. Since $K(\sum_i z_i)$ has degree $2g-2+4=2g+2$, $v \cdot \omega$ will have $2g+2$ zeros. The zeros can be of two types (possibly with multiplicity): (i) a common zero for all the entries of $\omega$ simultaneously, or (ii) some entries of $\omega$ stay non-zero. We will denote the number of zeros of type (i) by $b$. For these cases, the map $f=[\omega]$ stays regular since the zero is common to all components and is removed once we projectivize. For the zeros of type (ii), the image of $f$ takes values in $\{\lambda \in N \mid  v \cdot \lambda=0\}$, which consists of two points. Since every value is attained $d=\deg f$ many times with multiplicity, there are $2\deg f$ zeros of type (ii). Summing up gives $2g+2=b+2d$, i.e.\ $d=g+1-\frac{b}{2}$.

\paragraph{\textbf{Tree-level.}} Let us first express the tree-level solution in this language, which we already know to be unique. Since $d \ge 1$, the degree computation above implies $d=1$ and $b=0$. Therefore, $f$ is an isomorphism. Thus, we will let $\omega_0$ be the unique vector-valued meromorphic differential on $N$ corresponding to the tree-level solution, i.e.\ satisfying $\omega=f^*\omega_0$. Let us notice that for $\lambda \in N$, $[\omega_0(\lambda)]=[\omega(f^{-1}(\lambda))]=f(f^{-1}(\lambda))=\lambda$, where we used that the Jacobian in the pullback does not matter projectively.

Below, we will need the property that pointwise $\omega_0 \cdot \bar{\omega}_0(\lambda)>0$, except on a measure zero set. This follows from elementary kinematics. Let $\omega_0(\lambda)=a+i\, b$ with $a,\, b \in \RR^{1,2}$ real vectors. The saddle-point equation gives $\omega_0 \cdot \omega_0(\lambda)=0$, i.e.\ $a \cdot b=0$ and $a^2=b^2$ by decomposing into real and imaginary parts. Thus $a$ and $b$ are either both spacelike, lightlike or timelike. In Minkowski signature, two timelike vectors cannot be orthogonal. Thus $a$ and $b$ are both lightlike or spacelike. Therefore $\omega_0 \cdot \bar{\omega}_0=a^2+b^2\ge 0$. Equality $\omega_0 \cdot \bar{\omega}_0(\lambda)=0$ implies that $a$ and $b$ are proportional and thus $\omega_0(\lambda)$ is a complex multiple of a real null vector and so $[\omega_0(\lambda)]=\lambda$ can be taken to be a real vector, which can at most happen on a real codimension-1 subset of $N$ which is of measure zero.

\paragraph{\textbf{Pulling back the tree-level solution.}} Let us go back to a general saddle solution $\omega$ and compare it to $f^*\omega_0$. At a point $z \in \Sigma$, $[\omega(z)]=f(z)$, while $[f^*\omega_0(z)]=[\omega_0(f(z))]=f(z)$, where we used $[\omega_0(\lambda)]=\lambda$ as shown above. Therefore, $\omega$ and $f^*\omega_0$ point in the same direction and thus there is a meromorphic function $\varphi$ such that $\omega=\varphi \, f^*\omega_0$. Now we reverse the comparison and define for generic $\lambda \in N$: $\tr_f \omega(\lambda):=\sum_{z \in f^{-1}(\lambda)} (f^{-1}|_{U_z})^*\omega(z)=\omega_0(\lambda)\sum_{z \in f^{-1}(\lambda)} \varphi(z)$. Here, $f^{-1}|_{U_z}$ is the inverse of $f$ defined on a neighborhood of $\lambda$ mapping to a neighborhood of $z$. $\tr_f \omega$ is a single-valued meromorphic differential on $N$ (even when $f$ has ramification points). The only possible poles are at $p_i$, where the inverse image $f^{-1}(p_i)$ includes the marked points $z_i$ and we have $\Res_{\lambda_i} \tr_f \omega=p_i$. The poles with residues determine the differential uniquely and thus $\omega_0=\tr_f \omega$ or, equivalently, $\sum_{z \in f^{-1}(\lambda)} \varphi(z)=1$.

\paragraph{\textbf{The on-shell action.}} Let us now compute $S=\frac{i}{2\pi}\int_\Sigma \omega \cdot \wedge \bar{\omega}$ for a solution of this form. We have
\be
S=\frac{i}{2\pi}\int_\Sigma |\varphi|^2 |f^* \omega_0|^2=\frac{i}{2\pi}\int_N \sum_{z \in f^{-1}(\lambda)} |\varphi(z)|^2 |\omega_0|^2\ ,
\ee
where $|\omega_0|^2=\omega_0 \cdot \wedge \bar \omega_0$.
Using $\sum_{z \in f^{-1}(\lambda)} \varphi(z)=1$, we can write $\sum_{z \in f^{-1}(\lambda)} |\varphi(z)|^2=\frac{1}{d}+\sum_{z \in f^{-1}(\lambda)} |\varphi(z)-\frac{1}{d}|^2$. Therefore,
\be 
S=\frac{S_0}{d}+\frac{i}{2\pi}\int_N \sum_{z \in f^{-1}(\lambda)} |\varphi(z)-\tfrac{1}{d}|^2 |\omega_0|^2\ ,
\ee
where $S_0=\frac{i}{2\pi}\int_N |\omega_0|^2>0$ is the tree-level action. As discussed earlier, generically $i|\omega_0|^2(\lambda)$ is a positive measure away from a measure zero set since $\omega_0 \cdot \bar \omega_0$ is pointwise positive and $i \, \d \lambda \wedge \d \bar \lambda$ is a positive measure. Thus the second term is non-negative and zero if and only if $\varphi(z)=\frac{1}{d}$.
Therefore, $S \ge \frac{S_0}{g+1}$, where we used that $d=g+1-\frac{b}{2}$. Equality holds if and only if $b=0$ and $\varphi(z)=\frac{1}{d}=\frac{1}{g+1}$. Thus we find $\omega=\frac{1}{g+1}\, f^*\omega_0$ for the most dominant saddles. 
We can compute the ramification indices $e_{i}$ near $z_i$ by comparing residues,
\be 
p_i=\Res_{z_i} \omega=\frac{1}{d} \Res_{z_i} f^* \omega_0=\frac{e_{i}}{d} \Res_{\lambda_i} \omega_0= \frac{e_{i}}{d}\, p_i\ .
\ee
It follows that $e_i=d$. The Riemann--Hurwitz formula gives $2g-2=-2d+\sum_i (e_i-1)$. This formula is satisfied for $e_{i=1,...,4}=d=g+1$ and therefore, there cannot be further ramification points. Therefore, $\omega$ corresponds to a Gross--Mende saddle. An $\omega$ of this form can be checked to be indeed a saddle.

\paragraph{\textbf{Complexification.}} 
We now extend the argument away from the real slice. For this, we have to define the action on the complexification of moduli space. We think of a point on the complexification as a pair of punctured Riemann surfaces $(\Sigma,\Sigma')$ describing left- and right-movers, together with a homotopy class of an orientation-preserving homeomorphism $\psi: \Sigma \to \Sigma'$ keeping track of the relative markings. Holomorphic coordinates on the complexification are given by $(m,\bar{m}')$ with $m$ and $m'$ the collection of moduli on the two surfaces. We denote the analytic continuations of $\partial X$ and $\bar \partial X$ by $\omega$ and $\bar \omega'$. They are meromorphic differentials on $\Sigma$ and $\Sigma'$ respectively with simple poles at the insertions, $\Res_{z_i} \omega=p_i$ and $\Res_{z_i'} \omega'=p_i$. On the real slice, $\omega+\bar\omega'$ is an exact form and the analytically continued statement is the exactness of $\d X^\CC:=\omega+\psi^*\bar\omega'$ on $\Sigma$. The saddle-point equations are still $\omega^2=0$ and $\omega'^2=0$.
\paragraph{\textbf{Analytically continued action.}} The analytically continued action is $S^\CC=\frac{i}{2\pi} \int_\Sigma \omega \cdot \wedge\psi^* \bar \omega'$. This agrees with $S$ on the real slice and since the integral over $\Sigma$ can be evaluated cohomologically via the Riemann bilinear identities on the punctured surface, it only depends on $(m,\bar m')$. It is therefore a holomorphic function on $\mathcal{M}_{g,4}^\CC$ and defines the analytic continuation of $S$. 

We can re-express $\Re S^\CC$ in the following useful way,
\begin{align} 
\Re S^\CC&=\frac{i}{4\pi} \int_\Sigma |\omega|^2+\frac{i}{4\pi} \int_\Sigma |\psi^* \omega'|^2 \nonumber\\
&\qquad- \frac{1}{2\pi}\int_\Sigma(\omega-\psi^* \omega') \cdot \wedge \d \Im X^\CC\nonumber\\
&=\frac{i}{4\pi} \int_\Sigma |\omega|^2+\frac{i}{4\pi} \int_{\Sigma'} |\omega'|^2\ ,
\end{align}
where we used that $\d X^\CC=\omega+\psi^* \bar\omega'$ is exact. Thus the real part of the action is exactly the average of the action for $\omega$ and $\omega'$. 

We can then apply the argument above to $\omega$ and $\omega'$ separately. Away from the real slice $\Re \oint_\gamma \omega \ne 0$, but this property was actually not used above and the argument goes through. Thus $\Re S\ge \frac{S_0}{g+1}$ holds and is saturated only when $\omega=\frac{1}{d} f^* \omega_0$ and $\omega'=\frac{1}{d} f'^* \omega_0$. In order to qualify as a solution, we also need exactness of $\omega+\psi^*\bar\omega'=\frac{1}{d}(f^*\omega_0+(f' \circ \psi)^*\bar \omega_0)$. We can compute
\be 
\oint_\gamma (\omega+\psi^* \bar \omega')=\frac{1}{d} \Big(\oint_{f \circ \gamma} \omega_0+\oint_{f' \circ \psi \circ \gamma} \bar{\omega}_0\Big)\ . \label{eq:exactness check}
\ee
We can view $\oint_\gamma \omega_0$ as a map $H_1(N \setminus [p_i]) \to i\, \RR^{1,2}$ that collects the residues. Since the momenta are generic, this map is injective and therefore vanishing of \eqref{eq:exactness check} means that $f_*=(f' \circ \psi)_*$ as a map in homology of the punctured surfaces.

It remains to compute the full action for such a solution. It is convenient to write $X=\sum_i p_i G(z,z_i)$, with $G(z,w)$ the symmetric Green's function of the Laplacian. On the real slice, we can use Stokes' theorem to evaluate
\begin{align} 
S&=s \chi_s+t \chi_t\ , \\ \qquad \chi_s&=G_{12}+G_{34}-G_{13}-G_{24}\ , \\
\chi_t&=G_{14}+G_{23}-G_{13}-G_{24}\ ,
\end{align}
where $G_{ij} \equiv G(z_i,z_j)$.
It thus suffices to discuss the analytic continuation of $\chi_s^\CC$, the treatment of $\chi_t^\CC$ is identical.
Take $p_1$, $p_2$ and $p_3$ as a basis for the three-dimensional space that they span and write $X=\sum_{j=1}^3 p_j X^{(j)}$. Then $\chi_s=X^{(1)}(z_2)-X^{(1)}(z_3)$. The analytic continuation is therefore given by
\begin{align}
\chi_s^\CC&=\int_{\gamma_{32}} \omega^{(1)}+\int_{\psi(\gamma_{32})} \bar\omega'^{(1)}\nonumber\\
&=2 \Re \int_{\psi(\gamma_{32})} \omega'^{(1)}+ \frac{1}{d} \int_{f(\gamma_{32}) \cdot (f'(\psi(\gamma_{32}))^{-1}}\omega_0^{(1)}\ ,
\end{align}
where $\gamma_{32}$ is a path connecting $z_3$ and $z_2$ and $\cdot$ denotes concatenation of paths. This is a closed contour integral and picks up the residues of $\omega_0^{(1)}$ (which are $+1$ at $\lambda=[p_1]$ and $-1$ at $\lambda=[p_4]$). The first term evaluates to $\frac{\chi_{s,0}}{d}$ with $\chi_{s,0}$ the tree-level value as on the real slice. Therefore, we have $\chi_s^\CC=\frac{1}{d}(\chi_{s,0}+2\pi i n_s)$ with $n_s \in \ZZ$. For the action, this finally gives
\be 
S^\CC=\frac{1}{g+1}\big(S_0+2\pi i (n_s s+n_tt)\big)\ , \label{eq:complex action}
\ee
with $n_s,\, n_t \in \ZZ$.

\paragraph{\textbf{Summary.}} Let us summarize the characterization of complex Gross--Mende saddles. The surfaces $\Sigma$ and $\Sigma'$ are determined by a choice of covering map $f_{\boldsymbol\sigma}$ and $f_{\boldsymbol{\sigma}'}$, which in turn are specified by the monodromies $\sigma_1,\dots,\sigma_4 \in S_d$ with $\sigma_i \sim (1 \dots d)$, satisfying $\sigma_1\sigma_2\sigma_3\sigma_4=\mathds{1}$ and up to overall conjugation and likewise for $\sigma_i'$. Additionally, we have to specify the relative marking $\psi: \Sigma \to \Sigma'$ given by a homeomorphism of the punctured surfaces which has to satisfy $(f_{\boldsymbol \sigma})_*=(f_{\boldsymbol{\sigma}'} \circ \psi)_*$ as a map in homology of the punctured surface. The data $(\sigma,\Sigma',\psi)$ defines a saddle and has action given by \eqref{eq:complex action}.

\end{document}